\documentclass[journal,onecolumn]{IEEEtran}

\usepackage{amsmath,amssymb,bm}
\usepackage{microtype}
\usepackage{etoolbox}
\usepackage{tikz}
\usetikzlibrary{arrows.meta}
\newcounter{algorithm}
\renewcommand{\thealgorithm}{\arabic{algorithm}}
\newcommand{\algorithmtitle}[2]{%
  \refstepcounter{algorithm}\label{#2}%
  \noindent\textbf{Algorithm \thealgorithm}~#1\par\smallskip}
\usepackage{enumitem}
\newenvironment{decodingalgorithm}[3][!t]{%
  \begin{figure}[#1]\centering
  \begin{minipage}{\columnwidth}\small
  \hrule\smallskip
  \algorithmtitle{#2}{#3}\hrule\smallskip
}{%
  \smallskip\hrule
  \end{minipage}\end{figure}
}
\newenvironment{algorithmsteps}{%
  \begin{enumerate}[label=\arabic*),leftmargin=1.6em,
    itemsep=3pt,topsep=4pt,parsep=0pt]
}{\end{enumerate}}
\newenvironment{algorithmsubsteps}{%
  \begin{enumerate}[label=\alph*),leftmargin=1.3em,
    itemsep=2pt,topsep=2pt,parsep=0pt]
}{\end{enumerate}}
\usepackage{booktabs}
\usepackage{array}
\usepackage{cite}

\makeatletter
\patchcmd{\@begintheorem}{\textit}{\textbf}{}%
  {\PackageError{paper}{Unable to set bold theorem headings}{}}
\patchcmd{\@begintheorem}{\indent}{\noindent}{}%
  {\PackageError{paper}{Unable to remove theorem indent}{}}
\patchcmd{\@opargbegintheorem}{\textit}{\textbf}{}%
  {\PackageError{paper}{Unable to set bold optional theorem headings}{}}
\patchcmd{\@opargbegintheorem}{\indent}{\noindent}{}%
  {\PackageError{paper}{Unable to remove optional theorem indent}{}}
\patchcmd{\@makecaption}{\footnotesize\box\@tempboxa\hfil}{\footnotesize\hfil\box\@tempboxa\hfil}{}%
  {\PackageError{paper}{Unable to center figure captions}{}}
\makeatother

\usepackage{hyperref}
\usepackage[section]{placeins}
\hypersetup{hidelinks,
  pdftitle={Bounded-Distance Decoding of Twisted Generalized Roth--Lempel Codes},
  pdfsubject={Bounded-distance decoding of twisted generalized Roth--Lempel codes and twisted generalized Reed--Solomon codes},
  pdfkeywords={bounded-distance decoding, twisted Reed--Solomon codes, Roth--Lempel codes, Hankel matrices, finite fields}}

\newenvironment{proof}{\begin{IEEEproof}}{\end{IEEEproof}}

\newtheorem{theorem}{Theorem}
\newtheorem{lemma}[theorem]{Lemma}
\newtheorem{proposition}[theorem]{Proposition}
\newtheorem{corollary}[theorem]{Corollary}
\newtheorem{definition}[theorem]{Definition}
\newtheorem{remark}{Remark}
\AtBeginEnvironment{remark}{\itshape}
\newtheorem{example}{Example}

\DeclareMathOperator{\rank}{rank}
\DeclareMathOperator{\wt}{wt}
\DeclareMathOperator{\ev}{ev}
\DeclareMathOperator{\diag}{diag}
\DeclareMathOperator{\adj}{adj}
\DeclareMathOperator{\supp}{supp}

\newcommand{\F}{\mathbb{F}}
\newcommand{\C}{\mathcal{C}}
\newcommand{\D}{\mathcal{D}}
\newcommand{\PP}{\mathcal{P}}
\newcommand{\ba}{\boldsymbol{\alpha}}
\newcommand{\bv}{\boldsymbol{v}}
\newcommand{\be}{\boldsymbol{e}}
\newcommand{\by}{\boldsymbol{y}}
\newcommand{\bx}{\boldsymbol{x}}
\newcommand{\bc}{\boldsymbol{c}}
\newcommand{\bd}{\boldsymbol{d}}

\newcommand{\fin}{\mathrm{fin}}
\newcommand{\fail}{\textnormal{\textsf{fail}}}
\newcommand{\Hm}{\mathsf{H}}
\newcommand{\bs}{\mathsf{b}}

\title{Bounded-Distance Decoding of Twisted Generalized Roth--Lempel Codes}
\author{Huiyue~Lei and Qi~Liu%
\thanks{Huiyue Lei is with the School of Mathematical Sciences, Capital Normal University, Beijing 100048, China (e-mail: 2250501037@cnu.edu.cn).}%
\thanks{Qi Liu is with the School of Mathematical Sciences, Nanjing Normal University, Nanjing 210023, China (e-mail: QiLiu67@aliyun.com).}%
}
\begin{document}
\maketitle

\begin{abstract}
Existing decoders for twisted generalized Reed--Solomon (TGRS) and generalized Roth--Lempel codes often require minimum-distance or rate conditions to attain the full unique-decoding radius efficiently.
We develop deterministic decoding algorithms for a single-twist family of twisted generalized Roth--Lempel (TGRL) codes without these conditions, using $O(n^2)$ field operations.
Our two-stage method first performs list decoding on the punctured code and then handles the remaining boundary case through a transformation involving the shortened code.
A key algebraic ingredient expresses the relevant syndrome equations in terms of a single unknown parameter, enabling polynomial greatest common divisor computations.
For an $[n+2,k]_q$ code in this family and any $0\le r\le\lfloor(n+2-k)/2\rfloor$, the algorithm either returns a nearest codeword in the Hamming ball of radius $r$ centered at the received word or certifies that this ball contains no codeword.
The same approach yields the corresponding guarantee, with the same complexity, for the associated family of $[n,K]_q$ single-twist TGRS codes at any radius $0\le r\le\lfloor(n-K)/2\rfloor$.
For both families, this guarantee holds even when $r$ exceeds the unique-decoding radius $\tau=\lfloor(d-1)/2\rfloor$, where $d$ is the minimum distance of the code.
At their maximal radii, both algorithms correct every error of weight at most $\tau$ without knowing $d$.
\end{abstract}


\section{Introduction}
\label{sec:intro}
Let $q$ be a prime power and $\F_q$ be the finite field with $q$ elements. An $[n, k]_q$ linear code $\C$ over $\F_q$ is a $k$-dimensional subspace of $\F_q^n$. The minimum distance of $\C$, denoted by $d(\C)$, is the minimum Hamming weight of any nonzero codeword in $\C$. The code $\C$ is said to be maximum distance separable (MDS) if $d(\C) = n-k+1$. Generalized Reed--Solomon (GRS) codes are among the best-known MDS codes. Because of their strong error-correcting capability, fast decoding algorithms, and flexible construction, GRS codes are widely used in data storage, burst error correction, and network coding. This raises the question of which related code families also admit efficient decoding.

Codes that are not monomially equivalent to any GRS code,
called non-GRS codes, have attracted considerable
attention in recent years. In 1989, Roth and Lempel~\cite{roth1989} introduced Roth--Lempel codes by appending two extension columns to a GRS generator matrix and proved that they can be MDS and non-GRS. More recently, studies of generalized Roth--Lempel (GRL) codes have addressed the construction of MDS and near-MDS (NMDS) codes and the properties of their hulls, yielding many non-GRS examples.

Twisted generalized Reed--Solomon (TGRS) codes provide
another construction of non-GRS codes. They are constructed by adding twisted monomials to
the message polynomials of GRS codes. Different choices of twist parameters and hooks give
rise to different families of TGRS codes. See~\cite{beelen2022,hu2025} for the construction. Combining polynomial twisting with two extension
coordinates leads to twisted generalized Roth--Lempel
(TGRL) codes, the main object of this work.

Once the constructions and minimum-distance properties of these non-GRS codes are established, a natural next question is how to decode them efficiently. Although GRL and TGRS codes are variants of GRS codes and GRS decoding algorithms have been well studied, decoding GRL and TGRS codes remains challenging because twisting and extension coordinates disrupt the algebraic structure of GRS codes.

For general linear codes, we consider three decoding problems:
unique decoding, list decoding, and bounded-distance decoding.
Given a received word and a decoding radius, bounded-distance
decoding asks for a codeword in the corresponding Hamming ball.
If no such codeword exists, the decoder declares failure.

In the unique and list decoding settings, several algorithms have been developed for TGRS, Roth--Lempel, and GRL codes. Beelen et al.\ first decoded $t$-twist Reed--Solomon codes by guessing the twisted coefficients and calling a standard unique or list decoder $q^t$ times~\cite{beelen2017,beelen2018}, and later gave a faster key-equation decoder that may fail for some error patterns~\cite{beelen2022}. For unique decoding, Sun et al.~\cite{sun2025} used the Euclidean algorithm to decode two classes of MDS TGRS codes in $O(qn)$ field operations, and Wang et al.~\cite{wang2025} extended this method to single-twist MDS or almost-MDS (AMDS) TGRS codes in $O(n^2)$ operations. Other unique decoders for specific MDS or near-MDS
TGRS codes and their extensions were obtained via
the Berlekamp--Massey algorithm~\cite{jiayuesun2025}.
Decoders based on Gaussian elimination~\cite{zhang2025}
and error-correcting pairs~\cite{heliao2023,liETGRS2025}
have complexity $O(n^3)$. Recently, Zhu and Jin~\cite{zhujin2026} applied the Guruswami--Sudan algorithm to obtain list and unique decoders for $t$-twist GRS codes and Roth--Lempel codes with one extension coordinate, using $O(n\log^2 n\log\log n+t)$ field operations
at fixed code rate and fixed interpolation multiplicity. For GRL codes with two extension coordinates, Sun et al.~\cite{sungrl2026} gave $O(n^2)$ unique and list decoders for MDS or AMDS codes. However, the existing decoders reviewed above that
avoid searching over $\mathbb{F}_q$ generally require
assumptions on the minimum distance or restrictions
on the code rate to attain the full unique-decoding
radius.

In the bounded-distance decoding setting, studies
have focused mainly on Reed--Solomon (RS) and GRS codes. On the complexity side, Guruswami and Vardy~\cite{guruswamivardy2005} proved that bounded-distance decoding of RS codes at radius $n-k-1$ is NP-hard over large finite fields, and Cheng and Wan~\cite{chengwan2007,chengwan2010} reduced the discrete logarithm problem over finite fields to bounded-distance decoding of RS codes at smaller radii. Gandikota et al.~\cite{gandikota2018} and Wan and Zhang~\cite{wanzhang2026} further proved NP-hardness at logarithmic and polynomial gaps below the covering radius, respectively. On the algorithmic side, Schmidt et al.~\cite{ssb2010} studied syndrome-based decoding of low-rate RS codes beyond $\lfloor(n-k)/2\rfloor$ via shift-register synthesis. Their algorithm succeeds for most error patterns. By contrast, bounded-distance decoding for TGRS, GRL, and TGRL codes has received little attention.

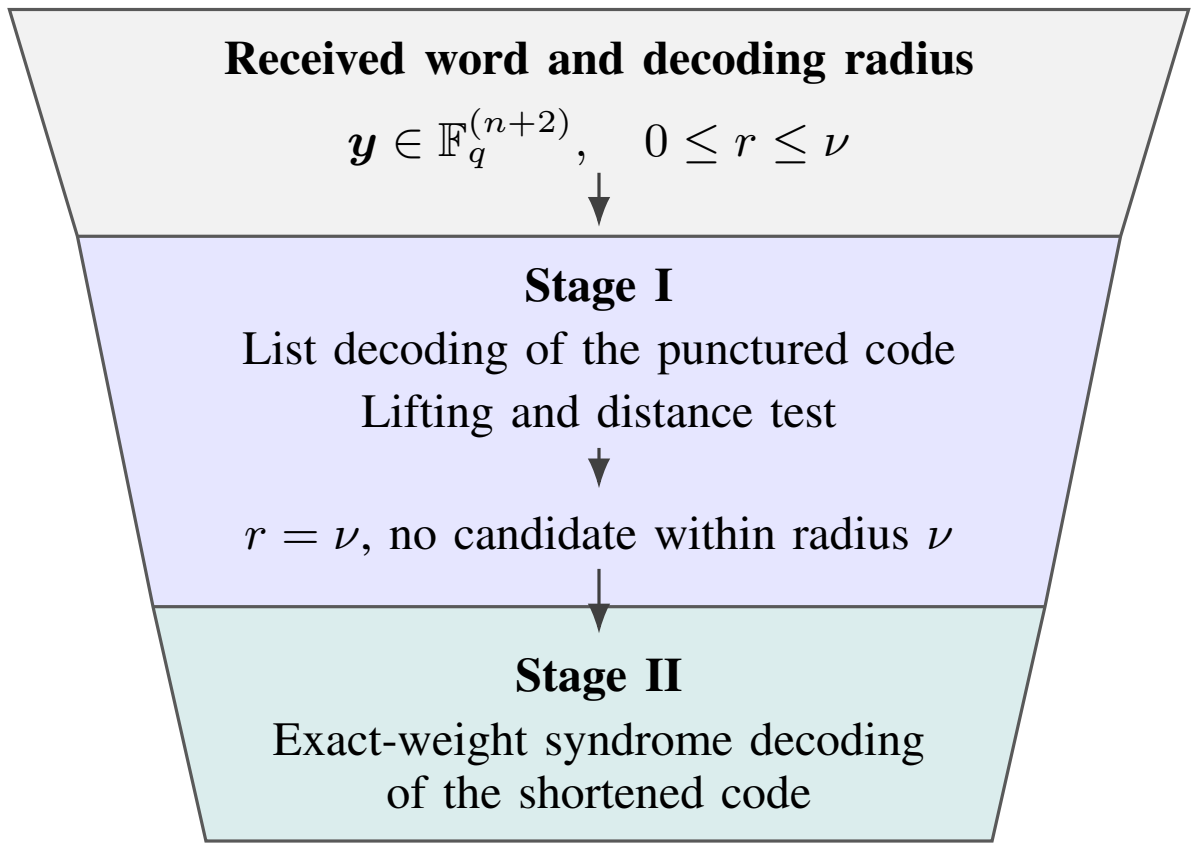
\begin{figure}[!ht]
\centering
\begin{tikzpicture}[
  font=\small,
  stage/.style={align=center,inner sep=1pt},
  flow/.style={-{Latex[length=2mm,width=1.5mm]},semithick,draw=black!75}
]
  \fill[black!5] (-3.9,0) -- (3.9,0) -- (3.45,-1.5) -- (-3.45,-1.5) -- cycle;
  \fill[blue!10] (-3.45,-1.5) -- (3.45,-1.5) -- (2.95,-3.95) -- (-2.95,-3.95) -- cycle;
  \fill[teal!14] (-2.95,-3.95) -- (2.95,-3.95) -- (2.6,-5.5) -- (-2.6,-5.5) -- cycle;
  \draw[semithick,black!65] (-3.9,0) -- (3.9,0) -- (3.45,-1.5)
    -- (2.95,-3.95) -- (2.6,-5.5) -- (-2.6,-5.5)
    -- (-2.95,-3.95) -- (-3.45,-1.5) -- cycle;
  \draw[semithick,black!65] (-3.45,-1.5) -- (3.45,-1.5);
  \draw[semithick,black!65] (-2.95,-3.95) -- (2.95,-3.95);

  \node[stage] at (0,-0.35) {\textbf{Received word and decoding radius}};
  \node[stage] at (0,-0.85) {$\by\in\F_q^{(n+2)},\quad 0\le r\le\nu$};
  \draw[flow] (0,-1.08) -- (0,-1.44);

  \node[stage] at (0,-1.85) {\textbf{Stage I}};
  \node[stage] at (0,-2.48) {List decoding of the punctured code\\[2pt] Lifting and distance test};
  \draw[flow] (0,-2.90) -- (0,-3.17);
  \node[stage] at (0,-3.48)
{$r=\nu$, no candidate within radius $\nu$};
  \draw[flow] (0,-3.70) -- (0,-4.13);

  \node[stage] at (0,-4.43) {\textbf{Stage II}};
  \node[stage] at (0,-5.00) {Exact-weight syndrome decoding\\ of the shortened code};
\end{tikzpicture}
\caption{Two-stage decoding framework for TGRL codes.}
\label{fig:framework}
\end{figure}

\textbf{Contribution of this work:}
To address these gaps, we propose bounded-distance decoding algorithms for single-twist TGRL codes~\cite{leiTGRL2026,chengzhu2026} and a related family of single-twist TGRS codes, without any assumption on the minimum distance or the code rate. For an $[n+2,k]_q$ single-twist TGRL code and any radius $0 \le r \le \nu$, where $\nu := \lfloor(n+2-k)/2\rfloor$, we use a two-stage strategy summarized in Figure~\ref{fig:framework}. 

Stage~I performs list decoding of the punctured code
up to radius $\nu-1$ and lifts the candidates to $\C$.
When $r=\nu$ and none of the candidates obtained in
Stage~I lies within distance $\nu$ of the received word,
Stage~II reduces the problem to exact-weight syndrome
decoding~\cite{peters2010,caminata2025} of the shortened
code, which is either a GRS code or a single-twist
TGRS code with twist parameter three.
For the shortened TGRS code with $n-k\ge3$,
we use Hankel systems and polynomial greatest
common divisor computations to obtain an $O(n^2)$
exact-weight syndrome decoder without knowing the
minimum distance (Theorem~\ref{thm:boundary}).

If the TGRL code $\C$ is neither MDS nor AMDS, then
$d(\C)\le n+1-k$, so its unique-decoding radius
$\lfloor(d(\C)-1)/2\rfloor$ is at most $\nu-1$.
Stage~I already covers this radius.
Whenever Stage~II is invoked, Stage~I has ruled out
all codewords at distance less than $\nu$ from $\by$.
Thus, even beyond the unique-decoding radius, Stage~II
deterministically finds a nearest codeword at distance
$\nu$ or certifies that $\C\cap B_\nu(\by)=\varnothing$.

As a result, our algorithms return a nearest codeword
whenever one exists within distance $r$ of the
received word and declare failure otherwise, using
$O(n^2)$ field operations, both for $[n+2,k]_q$
single-twist TGRL codes up to radius $\nu$ and for
$[n,K]_q$ single-twist TGRS codes with twist parameter
three up to radius $\lfloor(n-K)/2\rfloor$
(Theorem~\ref{thm:main}).
In particular, taking $r$ equal to the corresponding
upper bound corrects every error of weight at most
$\lfloor(d-1)/2\rfloor$ without knowing $d$.
Taking $r\le\lfloor(d-1)/2\rfloor$ gives unique
decoding at radius $r$ (Corollary~\ref{cor:radius}).
Tables~\ref{tab:tgrs-comparison} and~\ref{tab:rl-comparison} compare our unique decoders
with existing ones for TGRS and Roth--Lempel-type codes.

\begin{table}[!ht]
\setlength{\abovecaptionskip}{2pt}
\setlength{\belowcaptionskip}{2pt}
\caption{Comparison of Unique Decoding Algorithms for $[n,k,d]_q$ TGRS Codes}
\label{tab:tgrs-comparison}
\centering
\scriptsize\linespread{0.92}\selectfont
\setlength{\tabcolsep}{3pt}
\setlength{\extrarowheight}{0pt}
\setlength{\aboverulesep}{1.2pt}
\setlength{\belowrulesep}{1.2pt}
\renewcommand{\arraystretch}{0.92}
\begin{tabular}{@{}
  >{\raggedright\arraybackslash}p{0.160\linewidth}
  >{\raggedright\arraybackslash}p{0.140\linewidth}
  >{\raggedright\arraybackslash}p{0.210\linewidth}
  >{\raggedright\arraybackslash}p{0.225\linewidth}
  >{\raggedright\arraybackslash}p{0.215\linewidth}@{}}
\toprule
Reference & Method & Unique-decoding radius & Conditions & Complexity \\
\midrule
Sun et al.~\cite{sun2025} & Euclidean algorithm & $\lfloor(n-k)/2\rfloor$ & MDS & $O(nq)$ (even $n-k$), $O(n^2)$ (odd) \\
Jia--Yue--Sun~\cite{jiayuesun2025} & Berlekamp--Massey & $\lfloor(n-k)/2\rfloor$ / $\lfloor(n-k-1)/2\rfloor$ & MDS & $O(n^2 q)$ / $O(n^2)$ \\
Wang--Liu--Luo~\cite{wang2025} & Euclidean algorithm & $\lfloor(d-1)/2\rfloor$ & MDS or AMDS, $\alpha_i \ne 0$ & $O(n^2)$ \\
Zhang--Lin--Chen~\cite{zhang2025} & Gaussian elimination & $\lfloor(n-k-1)/2\rfloor$\textsuperscript{a} & MDS or NMDS & $O(n^3)$ \\
He--Liao~\cite{heliao2023} & Error-correcting pairs & $\lfloor(n-k-1)/2\rfloor$ & MDS or NMDS & $O(n^3)$ \\
Zhu--Jin~\cite{zhujin2026}, Thms.~3 and~4
& Guruswami--Sudan
& $\lfloor(n-k)/2\rfloor$
& MDS, fixed rate, constant $m$ with
  $k' < (n+k)^2/(4n(1+1/m)) + 1$
& $O(n\log^2 n\log\log n+t)$ \\
\midrule
\textbf{This work}, Cor.~\ref{cor:radius} & Hankel + GCD & $\lfloor(d-1)/2\rfloor$\textsuperscript{b} & Single twist with twist parameter three,
\textbf{no minimum-distance or rate assumption} & $O(n^2)$ \\
\bottomrule
\end{tabular}
\par\vspace{2pt}
\begin{minipage}{\linewidth}\scriptsize\linespread{0.92}\selectfont
\noindent Each row applies to the specific family of TGRS
codes studied in the corresponding work.
Here $t$ is the number of twists,
$t_i$ is the $i$th twist parameter,
$k' := k+\max_{1\le i\le t}t_i$ is the
pseudo-dimension defined in~\cite{zhujin2026},
and $m\ge 1$ is the Guruswami--Sudan
interpolation multiplicity.\\
\textsuperscript{a} Reaches $\lfloor(n-k)/2\rfloor$ for MDS codes when $n-k$ is odd.\\
\textsuperscript{b}
Taking $r=\lfloor(d-1)/2\rfloor$ gives unique
decoding at the full unique-decoding radius.
Taking $r=\lfloor(n-k)/2\rfloor$ corrects every
error of weight at most $\lfloor(d-1)/2\rfloor$
without knowing $d$.
\end{minipage}
\end{table}

\begin{table}[!ht]
\setlength{\abovecaptionskip}{2pt}
\setlength{\belowcaptionskip}{2pt}
\caption{Comparison of Unique Decoding Algorithms for $[N,k,d]_q$ Roth--Lempel-Type Codes}
\label{tab:rl-comparison}
\centering
\scriptsize\linespread{0.92}\selectfont
\setlength{\tabcolsep}{3pt}
\setlength{\extrarowheight}{0pt}
\setlength{\aboverulesep}{1.2pt}
\setlength{\belowrulesep}{1.2pt}
\renewcommand{\arraystretch}{0.92}
\begin{tabular}{@{}
  >{\raggedright\arraybackslash}p{0.185\linewidth}
  >{\raggedright\arraybackslash}p{0.165\linewidth}
  >{\raggedright\arraybackslash}p{0.155\linewidth}
  >{\raggedright\arraybackslash}p{0.260\linewidth}
  >{\raggedright\arraybackslash}p{0.185\linewidth}@{}}
\toprule
Reference & Method & Unique-decoding radius & Conditions & Complexity \\
\midrule
Zhu--Jin~\cite{zhujin2026}, Thm.~9 & Guruswami--Sudan & $\lfloor(N-k)/2\rfloor$ & MDS, fixed rate, constant $m > 4(N-1)(k-1)/(N-k)^2$ & $O(N\log^2 N\log\log N)$ \\
Sun et al.~\cite{sungrl2026}, Thms.~III.1, III.3 & Euclidean algorithm & $\lfloor(d-1)/2\rfloor$ & MDS or AMDS, $\alpha_i \ne 0$ & $O(N^2)$ \\
\midrule
\textbf{This work}, Cor.~\ref{cor:radius} & Two-stage, Hankel + GCD & $\lfloor(d-1)/2\rfloor$\textsuperscript{a} & Single-twist TGRL codes,
  \textbf{no minimum-distance or rate assumption}
& $O(N^2)$ \\
\bottomrule
\end{tabular}
\par\vspace{2pt}
\begin{minipage}{\linewidth}\scriptsize\linespread{0.92}\selectfont
\noindent Here $N$ denotes the code length: $N = n+1$ for the single-extension RL codes in~\cite{zhujin2026}, and $N = n+2$ for the two-extension GRL codes in~\cite{sungrl2026} and single-twist TGRL codes in this work, where $n$ is the number of evaluation points and $m \ge 1$ is the Guruswami--Sudan interpolation multiplicity.\\
\textsuperscript{a}
Taking $r=\lfloor(d-1)/2\rfloor$ gives unique
decoding at the full unique-decoding radius.
Taking $r=\lfloor(N-k)/2\rfloor$ corrects every
error of weight at most $\lfloor(d-1)/2\rfloor$
without knowing $d$.
\end{minipage}
\end{table}

\textbf{Organization:}
The rest of this paper is organized as follows. Section~\ref{sec:prelim} introduces basic notation, the two code families, and the decoding problems. Section~\ref{sec:moments} derives the parity-check matrix of the shortened code and the coefficient identities used in our decoding algorithms. Section~\ref{sec:stage1} gives the Stage~I list decoder for the punctured code, and Section~\ref{sec:tail} establishes the shortening reduction for Stage~II. Section~\ref{sec:boundary} develops the exact-weight syndrome decoder via Hankel systems and greatest common divisors. Section~\ref{sec:tgrs} treats the high-rate cases and bounded-distance decoding of the single-twist TGRS family. Section~\ref{sec:main} presents the bounded-distance decoder for TGRL codes, the main theorem, and an explicit example. Section~\ref{sec:conclusion} concludes the paper, and Appendix~\ref{app:auxiliary} provides a lower bound on the number of parameter
pairs yielding MDS or AMDS TGRL codes and an
$O(m^2)$ algorithm for solving nonsingular Hankel
systems.

\section{Preliminaries}
\label{sec:prelim}

\subsection{Notation and basic definitions}
\label{subsec:notation}

Let $q$ be a prime power and $\F_q$ the field of order $q$, with $\F_q^*:=\F_q\setminus\{0\}$ and algebraic closure $\overline{\F}_q$.
For vectors $\bx,\by$ of common length, $d(\bx,\by):=\wt(\bx-\by)$ is the Hamming distance and $\wt$ the Hamming weight.

Let $\C$ be an $[n,k]_q$ linear code. We denote its minimum Hamming distance by $d(\C)$ and the distance from a vector $\by\in\F_q^n$ to $\C$ by $d(\by,\C):=\min_{\bc\in\C}d(\by,\bc)$.
The code $\C$ is \emph{MDS} if $d(\C)=n-k+1$ and \emph{almost-MDS} (AMDS) if $d(\C)=n-k$.

For a nonnegative integer $m$, $\F_q[X]_{\le m}$
is the space of polynomials of degree at most $m$,
with $\deg0=-\infty$. We write $[X^j]p$ for the
coefficient of $X^j$ in $p$ and $p':=\partial_Xp$
for the formal derivative.
Polynomial gcds are taken monic when nonzero.

Generalized Reed--Solomon codes are the most widely studied MDS codes. Let us recall their definition. Let $\ba=(\alpha_1,\dots,\alpha_n)\in\F_q^n$ have pairwise distinct entries and let $\bv=(v_1,\dots,v_n)\in(\F_q^*)^n$.
The evaluation map is
\begin{equation*}
\ev_{\ba,\bv}\colon\F_q[X]\longrightarrow\F_q^n,\qquad
\ev_{\ba,\bv}(f):=(v_1f(\alpha_1),\dots,v_nf(\alpha_n)),
\end{equation*}
and $\ev_{\ba,\bv}(V):=\{\ev_{\ba,\bv}(f):f\in V\}$ for a subspace $V\subseteq\F_q[X]$.
For $1\le k\le n$,
\[
\operatorname{GRS}_k(\ba,\bv):=\ev_{\ba,\bv}\bigl(\F_q[X]_{\le k-1}\bigr).
\]

Two codes are \emph{monomially equivalent} if one
arises from the other by a coordinate permutation
and nonzero coordinate scalings.
A code is \emph{non-GRS} if it is not monomially
equivalent to any GRS code.

\subsection{Single-twist TGRS and TGRL codes}
\label{subsec:families}

We now introduce the two families of codes studied
in this paper: single-twist TGRL codes and
single-twist TGRS codes.

\begin{definition}\cite{leiTGRL2026}
\label{def:trl}
Let $3\le k<n\le q$, $0\le\ell\le k-1$,
$\eta\in\F_q^*$, and $\delta\in\F_q$.
Let $\ba,\bv$ be as above.
With
\begin{equation*}
S_{k,\ell,\eta}:=\Bigl\{\textstyle\sum_{j=0}^{k-1}f_jX^j+\eta f_\ell X^k:\ f_0,\dots,f_{k-1}\in\F_q\Bigr\}\subseteq\F_q[X]_{\le k},
\end{equation*}
the \emph{single-twist TGRL code} is
\begin{equation*}
\C=\C_{k,\ell}(\ba,\bv,\eta,\delta)
:=\bigl\{(\ev_{\ba,\bv}(f),\,f_{k-1},\,f_{k-2}+\delta f_{k-1}):f\in S_{k,\ell,\eta}\bigr\}\subseteq\F_q^{n+2}.
\end{equation*}
\end{definition}

For $1\le\ell\le k-3$, a generator matrix of $\C$ is
\[
G=
\begin{pmatrix}
v_1&\cdots&v_n&0&0\\
\vdots&&\vdots&\vdots&\vdots\\
v_1\alpha_1^{\ell-1}&\cdots&v_n\alpha_n^{\ell-1}&0&0\\
v_1(\alpha_1^\ell+\eta\alpha_1^k)&\cdots&
v_n(\alpha_n^\ell+\eta\alpha_n^k)&0&0\\
\vdots&&\vdots&\vdots&\vdots\\
v_1\alpha_1^{k-2}&\cdots&v_n\alpha_n^{k-2}&0&1\\
v_1\alpha_1^{k-1}&\cdots&v_n\alpha_n^{k-1}&1&\delta
\end{pmatrix}.
\]
The map $f\mapsto(\ev_{\ba,\bv}(f),f_{k-1},f_{k-2}+\delta f_{k-1})$ is injective because $\deg f\le k<n$ and the $\alpha_i$ are distinct, so $\C$ is an $[n+2,k]_q$ code.
For $f\in\F_q[X]_{\le k}$, the condition
$f\in S_{k,\ell,\eta}$ is equivalent to
$f_k=\eta f_\ell$.
Moreover, for $\ell=k-1$, the resulting family
is, up to monomial equivalence, the family of
twice-extended TGRS codes in~\cite[Def.~2.1]{chengzhu2026}. For further criteria for the MDS and AMDS properties of TGRL codes, see~\cite{leiTGRL2026}.

It is easy to see that, for $0\le\ell\le k-3$, shortening a TGRL code at its last two coordinates yields an $[n,k-2]_q$ TGRS code with twist parameter three in the sense of~\cite[Def.~1]{beelen2022}. More specifically, we define it as follows.

\begin{definition}
\label{def:tgrs}
Let $K+2<n\le q$, $0\le\ell<K$, and let $\ba,\bv,\eta$ be as above.
The \emph{single-twist TGRS code with twist parameter three} is
\begin{equation*}
\D=\D_{K,\ell}(\ba,\bv,\eta):=\ev_{\ba,\bv}(\PP_\ell)\subseteq\F_q^n,
\end{equation*}
where
\begin{equation*}
\PP_\ell:=\Bigl\{\textstyle\sum_{j=0}^{K-1}g_jX^j+\eta g_\ell X^{K+2}:\ g_0,\dots,g_{K-1}\in\F_q\Bigr\}.
\end{equation*}
\end{definition}

Since $\deg g\le K+2<n$ for every $g\in\PP_\ell$,
the evaluation map is injective on $\PP_\ell$,
so $\D$ is an $[n,K]_q$ linear code. For $K=k-2$ and $0\le\ell\le k-3$, we write $\D_\ell:=\D_{k-2,\ell}(\ba,\bv,\eta)$. Furthermore, for $\ell\in\{k-2,k-1\}$, shortening yields $\operatorname{GRS}_{k-2}(\ba,\bv)$ instead. Let $\C_{\fin}\subseteq\F_q^n$ be the puncture of $\C$ at the two extension coordinates:
\begin{equation*}
\C_{\fin}:=\ev_{\ba,\bv}(S_{k,\ell,\eta}).
\end{equation*}
Then $\C_{\fin}$ is a single-twist TGRS code with
twist parameter one and hook $\ell$~\cite{beelen2022}.

Hence, the decoding problem for TGRL codes can be reduced to decoding three families of codes: GRS codes and single-twist TGRS codes with twist parameters one and three, respectively.

\subsection{Decoding problems}
\label{subsec:contracts}

To formalize the decoding tasks for these code families, we recall the following standard decoding problems~\cite{guruswami2007,chengwan2007}.

\begin{definition}
\label{def:contracts}
\cite{elias1957,wozencraft1958,guruswami2007,chengwan2007}
Let $\C$ be an $[n,k]_q$ linear code, $\by\in\F_q^n$ a received word, and $r$ a nonnegative integer. Denote by
\[
B_r(\by):=\{\bx\in\F_q^n:d(\by,\bx)\le r\}
\]
the Hamming ball of radius $r$ centered at $\by$.
\begin{enumerate}[label=(\roman*),leftmargin=1.5em,itemsep=1pt,topsep=1pt]
\item \emph{List decoding}: Given a received word $\by$ and a decoding radius $r$, a list decoding algorithm outputs
\[
L_{\C}(\by,r):=\C\cap B_r(\by).
\]
\item \emph{Unique decoding}: For $r\le\lfloor(d(\C)-1)/2\rfloor$, a unique decoding algorithm outputs the codeword $\bc$ if $L_{\C}(\by,r)=\{\bc\}$, and $\fail$ if $L_{\C}(\by,r)=\varnothing$.
\item \emph{Bounded-distance decoding}: Given $\by$ and $r$, a bounded-distance decoding algorithm outputs an element of $L_{\C}(\by,r)$ if the intersection is nonempty, and declares decoding failure otherwise.
\end{enumerate}
\end{definition}

A list decoding algorithm immediately yields a
bounded-distance decoding algorithm by returning
any element of the list if it is nonempty and
declaring decoding failure otherwise. If $2r<d(\C)$, then $|L_{\C}(\by,r)|\le1$ for every $\by\in\F_q^n$, and both algorithms yield unique decoding at radius $r$. Thus, once $d(\C)$ is known, either algorithm can be used for unique decoding up to $\lfloor(d(\C)-1)/2\rfloor$, provided its guaranteed decoding radius reaches this bound. The resulting unique decoding algorithm, however, inherits the restrictions on the code parameters and the decoding radius, as well as the computational complexity, of the underlying algorithm.

The bounded-distance decoders developed in this
paper return a nearest codeword whenever the
decoding ball contains a codeword.
In our two-stage approach, if $r\ge1$ and
$\C\cap B_{r-1}(\by)=\varnothing$, then every
codeword in $\C\cap B_r(\by)$ lies at distance
exactly $r$ from $\by$.
Passing to syndromes leads to the following
exact-weight syndrome decoding
problem~\cite{bmvt1978,peters2010,caminata2025,lascala2026}.

\begin{definition}
\label{def:exact-weight}\cite{caminata2025}
Let $\C$ be an $[n,k]_q$ linear code with parity-check matrix $H\in\F_q^{(n-k)\times n}$, and let $0\le r\le n$ be an integer. Given a syndrome $\mathbf s\in\F_q^{n-k}$ and a target weight $r$, an \emph{exact-weight syndrome decoding} algorithm outputs an error vector $\be\in\F_q^n$ satisfying
\[
H\be^T=\mathbf s\qquad\text{and}\qquad \wt(\be)=r
\]
if such a vector exists, and declares decoding failure otherwise.
\end{definition}

Given a received word $\by\in\F_q^n$, set
$\mathbf s:=H\by^T$.
Then $\be\in\F_q^n$ satisfies $H\be^T=\mathbf s$
and $\wt(\be)=r$ if and only if
$\bc:=\by-\be$ belongs to $\C$ and satisfies
$d(\by,\bc)=r$.
Thus, returning the error vector $\be$ is
equivalent to returning the corresponding
codeword $\by-\be$.
In particular, for $r\ge1$, whenever
$\C\cap B_{r-1}(\by)=\varnothing$, solving
the exact-weight syndrome decoding problem for
$\mathbf s=H\by^T$ at weight $r$ yields
bounded-distance decoding at radius $r$.
Whenever a codeword is returned, it is a nearest
codeword to $\by$.

\subsection{GRS syndrome decoding}
\label{subsec:grs-syndrome}

As a building block for our syndrome decoder in
Section~\ref{sec:boundary}, we recall the formulas
for error-locator and error-evaluator polynomials
used in classical GRS syndrome decoding.

\begin{lemma}
\label{lem:grs-syndrome}
Let $J$ be an index set of size $u\ge0$ with distinct $\alpha_i\in\F_q$ for $i\in J$, and set $\Lambda(X):=\prod_{i\in J}(X-\alpha_i)=\sum_{h=0}^{u}\lambda_hX^h$ with $\lambda_u=1$.
\begin{enumerate}[label=(\roman*),leftmargin=1.5em,itemsep=1pt,topsep=1pt]
\item For $\epsilon_i\in\F_q^*$ with $i\in J$, let
$z_j:=\sum_{i\in J}\epsilon_i\alpha_i^j$ for $j\ge0$
and $\Hm_m:=(z_{a+b})_{0\le a,b<m}$
for $m\ge\max\{1,u\}$. Then $\rank\Hm_m=u$. If $u\ge1$, $\Hm_u$ is nonsingular and
\[
\Hm_u(\lambda_0,\dots,\lambda_{u-1})^T=-(z_u,\dots,z_{2u-1})^T.
\]
\item Suppose $u\ge1$ and $z_0,\dots,z_m\in\F_q$
with $m\ge u-1$ satisfy
\[
z_{j+u}+\sum_{h=0}^{u-1}\lambda_hz_{j+h}=0,\qquad 0\le j\le m-u.
\]
We define the evaluator polynomial and weighted error values by
\[
\Omega(X):=\sum_{a=0}^{u-1}\Bigl(\sum_{h=0}^{a}\lambda_{u-h}z_{a-h}\Bigr)X^{u-1-a},\qquad
\epsilon_i:=\frac{\Omega(\alpha_i)}{\Lambda'(\alpha_i)}.
\]
Then $\Omega(X)=\sum_{i\in J}\epsilon_i\Lambda(X)/(X-\alpha_i)$ and $\sum_{i\in J}\epsilon_i\alpha_i^j=z_j$ for $0\le j\le m$. The first $u$ moments uniquely determine the
weighted error values, and a common nonzero
scaling of $\Lambda$ and $\Omega$ leaves these
values unchanged.
\end{enumerate}
\end{lemma}

\begin{proof}
Part~(i) follows directly from~\cite[Lemma~4.16 and Proposition~4.17]{xambo2003}. For part~(ii), \cite[Problem~4.11]{xambo2003} gives $\Omega(X)=\sum_{i\in J}\epsilon_i\Lambda(X)/(X-\alpha_i)$. Expanding $\Omega/\Lambda$ at infinity yields $\sum_{i\in J}\epsilon_i\alpha_i^j=z_j$ for $0\le j<u$, and the common recurrence extends this to $0\le j\le m$.
\end{proof}

For an $[n,k,d]_q$ GRS code, let
$r=\lfloor(d-1)/2\rfloor$.
For $r=0$, the decoder returns the received word
if its syndrome is zero and declares failure
otherwise.
For $r>0$, let $z_0,\dots,z_{n-k-1}$ be the
syndrome components of the received word $\by$
with respect to the standard GRS parity-check matrix,
ordered by increasing powers of the evaluation points.
Set $\Hm_r:=(z_{a+b})_{0\le a,b<r}$
and $u=\rank\Hm_r$.
When a codeword lies within radius $r$,
Lemma~\ref{lem:grs-syndrome}(i) guarantees that
$u$ is the error weight and that $\Hm_u$ is
nonsingular if $u>0$.
If $u=0$, the decoder returns $\by$ if its
syndrome is zero and declares failure otherwise.
For $u>0$, the decoder declares failure if
$\Hm_u$ is singular or if the error-locator
polynomial obtained from the Hankel system does
not have $u$ distinct roots among the evaluation
points.
Part~(ii) then recovers the weighted error values,
from which the error values are obtained by dividing
by the corresponding nonzero parity-check multipliers.
The decoder returns $\by-\be$ if the recovered
error vector $\be$ has weight $u$ and its syndrome
agrees with that of the received word.
Otherwise, it declares failure.
Since $2r\le n-k\le q$,
Proposition~\ref{prop:hankel-structured} applies.
Computing the syndrome, evaluating the polynomials,
and verifying the error vector also require
at most $O(n^2)$ field operations.
Thus, the unique decoder uses $O(n^2)$ field
operations and allows a zero evaluation point.

\section{Parity-Check Matrices}
\label{sec:moments}

To obtain the parity-check matrices of $\C_{\fin}$ and $\D_\ell$, we express polynomial coefficients using linear functionals on $\F_q^n$. Throughout the subsequent analysis, we set $s:=n-k$
and define
\begin{equation*}
P(X):=\prod_{i=1}^n(X-\alpha_i),\qquad
u_i:=P'(\alpha_i)^{-1},\qquad
w_i:=u_i/v_i,
\end{equation*}
and
\[
\chi_{j,i}:=[X^j]\frac{P(X)}{X-\alpha_i},
\qquad 0\le j<n,\quad 1\le i\le n.
\]
For $\bx\in\F_q^n$, define
\begin{equation*}
M_j(\bx):=\sum_{i=1}^n w_i\alpha_i^jx_i,\qquad j\ge0,
\end{equation*}
\begin{equation*}
L_j(\bx):=\sum_{i=1}^n w_i\chi_{j,i}x_i,\qquad 0\le j<n.
\end{equation*}

\begin{lemma}
\label{lem:moment}
Let $f\in\F_q[X]_{\le n-1}$ and $\bx=\ev_{\ba,\bv}(f)$.
Then
\[
M_j(\bx)=[X^{n-1}]\bigl(X^jf(X)\bmod P(X)\bigr),\qquad j\ge0,
\]
and $f_j=L_j(\bx)$ for $0\le j<n$.
If $\deg f\le k$, then
\begin{equation*}
M_j(\bx)=0,\quad 0\le j\le s-2,
\qquad
M_{s-1}(\bx)=f_k.
\end{equation*}
\end{lemma}

\begin{proof}
By Lagrange interpolation,
\[
f(X)=\sum_{i=1}^n f(\alpha_i)u_i
\frac{P(X)}{X-\alpha_i}.
\]
Let $g(X):=X^jf(X)\bmod P(X)$.
Since $g(\alpha_i)=\alpha_i^jf(\alpha_i)$,
Lagrange interpolation gives
\[
g(X)=\sum_{i=1}^n
\alpha_i^jf(\alpha_i)u_i
\frac{P(X)}{X-\alpha_i}.
\]
Since each $P(X)/(X-\alpha_i)$ is monic of
degree $n-1$, we obtain
$[X^{n-1}]g
=\sum_{i=1}^n w_i\alpha_i^jx_i
=M_j(\bx)$.
Comparing the coefficients of $X^j$ in the
interpolation formula for $f$ gives
$f_j=L_j(\bx)$ for $0\le j<n$.
If $\deg f\le k$, then $\deg(X^jf)<n$
for $0\le j\le s-1$, and the remaining
identities follow.
\end{proof}

For $0\le\ell\le k-1$, define $\Hm_{\fin,\ell}\in\F_q^{s\times n}$
by taking its $i$th column to be
\begin{equation*}
w_i
\begin{pmatrix}
(\alpha_i^j)_{j=0}^{s-2}\\[1mm]
\alpha_i^{s-1}-\eta\chi_{\ell,i}
\end{pmatrix},
\qquad 1\le i\le n.
\end{equation*}
The first block is empty for $s=1$.
Since every $f\in S_{k,\ell,\eta}$ satisfies $f_k=\eta f_\ell$,
Lemma~\ref{lem:moment} gives
$\C_{\fin}\subseteq\ker\Hm_{\fin,\ell}$.
The first $s-1$ rows are linearly independent,
and
$\Hm_{\fin,\ell}\ev_{\ba,\bv}(X^k)^T
=(0,\dots,0,1)^T$.
Hence $\rank\Hm_{\fin,\ell}=s$, so $\Hm_{\fin,\ell}$
is a parity-check matrix of the punctured code $\C_{\fin}$.

To obtain a parity-check matrix for the shortened
code $\D_\ell$, we first express $M_s(\bx)$ and
$M_{s+1}(\bx)$ in terms of the coefficients of $f$. We put
\begin{equation*}
\sigma_1:=\sum_{i=1}^n\alpha_i,\qquad
\sigma_2:=\sum_{1\le i<j\le n}\alpha_i\alpha_j,\qquad
h_2:=\sigma_1^2-\sigma_2,
\end{equation*}
so that $P(X)=X^n-\sigma_1X^{n-1}+\sigma_2X^{n-2}-\cdots$.
For $\bx=\ev_{\ba,\bv}(f)$ with $\deg f\le k$, Lemma~\ref{lem:moment} gives
\begin{equation*}
M_s(\bx)=f_{k-1}+\sigma_1f_k,\qquad
M_{s+1}(\bx)=f_{k-2}+\sigma_1f_{k-1}+h_2f_k.
\end{equation*}
The polynomials corresponding to codewords of
$\D_\ell$ satisfy $f_{k-1}=f_{k-2}=0$
and $f_k=\eta f_\ell$.
This gives the following parity-check matrix.

\begin{proposition}
\label{prop:pcm-desc}\cite[Thm.~3]{hu2025}
Let $3\le k<n\le q$ and $0\le\ell\le k-3$.
The matrix $\Hm_\ell\in\F_q^{(s+2)\times n}$ with $i$th column
\begin{equation*}
w_i
\begin{pmatrix}
(\alpha_i^j)_{j=0}^{s-2}\\[1mm]
\alpha_i^s-\sigma_1\alpha_i^{s-1}\\
\alpha_i^{s+1}-h_2\alpha_i^{s-1}\\
\alpha_i^{s-1}-\eta\chi_{\ell,i}
\end{pmatrix},
\qquad1\le i\le n,
\end{equation*}
is a parity-check matrix of $\D_\ell$ and has rank $s+2$. The first block has $s-1$ entries and is empty for $s=1$.
\end{proposition}

\begin{remark}
\label{rem:pcm-complexity}
The parity-check matrix $\Hm_\ell$ can be constructed in $O(n^2)$ field operations. Indeed, expanding $P(X)=\prod_{i=1}^n(X-\alpha_i)$ iteratively takes $O(n^2)$ operations and directly yields $\sigma_1$, $\sigma_2$, and $h_2$. For each $1\le i\le n$, evaluating $P'(\alpha_i)$ by Horner's rule and computing $\chi_{\ell,i}=[X^\ell](P(X)/(X-\alpha_i))$ via synthetic division each take $O(n)$ operations, giving all $w_i$ and $\chi_{\ell,i}$ in $O(n^2)$ operations. Generating the powers $\alpha_i^j$ for $0\le j\le s+1$ and assembling the $s+2$ rows of $\Hm_\ell$ then takes $O(ns)=O(n^2)$ operations. Consequently, for any $\by'\in\F_q^n$, computing both $\Hm_\ell$ and the syndrome $\Hm_\ell(\by')^T$ costs $O(n^2)$ field operations.
\end{remark}

\section{Stage I: List Decoding of the Punctured Code}
\label{sec:stage1}

In Stage~I of our decoding framework, we compute
all codewords of the punctured code $\C_{\fin}$
within radius $\rho$ of the punctured received word
and lift them to $\C$.
Specifically, for
$\by=(\by_{\fin},y_{n+1},y_{n+2})\in\F_q^{n+2}$,
we put $\by_{\fin}:=(y_1,\dots,y_n)$ and
\begin{equation*}
\rho:=\Bigl\lfloor\frac{s}{2}\Bigr\rfloor.
\end{equation*}

Every $\bc\in\operatorname{GRS}_{k+1}(\ba,\bv)$ is the weighted evaluation of a unique $f\in\F_q[X]_{\le k}$, and Lemma~\ref{lem:moment} gives $M_{s-1}(\bc)=f_k$ and $L_\ell(\bc)=f_\ell$.
Hence,
\begin{equation*}
L_{\C_{\fin}}(\by_{\fin},\rho)
=\bigl\{\bc\in\operatorname{GRS}_{k+1}(\ba,\bv):
M_{s-1}(\bc)=\eta L_\ell(\bc),\ d(\by_{\fin},\bc)\le\rho\bigr\}.
\end{equation*}

This characterization reduces the computation of
$L_{\C_{\fin}}(\by_{\fin},\rho)$ to decoding the
containing GRS code $\operatorname{GRS}_{k+1}(\ba,\bv)$
up to radius $\rho$ and retaining only those
candidates satisfying
$M_{s-1}(\bc)=\eta L_\ell(\bc)$.
For unique decoding of GRS codes, Gao's
algorithm~\cite[Thm.~3.3 and Sec.~5]{gao2003}
applies to $(y_i/v_i)_{i=1}^n$ and allows
arbitrary distinct evaluation points.
For list decoding, we use the result
of~\cite{sungrl2026}.

\begin{lemma}
\label{lem:grs-decoding}
Let $\mathcal G=\operatorname{GRS}_k(\ba,\bv)$
be an $[n,k,d]_q$ GRS code, where
$d=n-k+1\ge2$.
For a received word $\by\in\F_q^n$,
the following hold.
\begin{enumerate}[label=(\roman*),leftmargin=1.5em,
itemsep=1pt,topsep=1pt]
\item There exists a unique decoder for
$\mathcal G$ with decoding radius
$\lfloor(d-1)/2\rfloor$ and complexity
$O(n^2)$ field operations~\cite{gao2003}.
\item If all evaluation points are nonzero
and $d\ge4$ is even, there exists a list
decoder for $\mathcal G$ with decoding radius
$d/2$ and complexity
$O(n^2)$ field operations~\cite{sungrl2026}.
\end{enumerate}
\end{lemma}

Using Lemma~\ref{lem:grs-decoding}, we readily
obtain a list decoding algorithm for $\C_{\fin}$
with decoding radius $\rho$.
We first compute the radius-$\rho$ list of
$\operatorname{GRS}_{k+1}(\ba,\bv)$, which has
minimum distance $s$, and then retain only
the codewords satisfying
$M_{s-1}(\bc)=\eta L_\ell(\bc)$.

\emph{Cases $s=1,2$.}
For $s=1$, $\rho=0$ and
$\operatorname{GRS}_n(\ba,\bv)=\F_q^n$,
so the list is $\{\by_{\fin}\}$.
For $s=2$, the single parity-check condition is
$\sum_i w_i c_i=0$.
Let $z_0:=\sum_i w_i y_i$.
The list is $\{\by_{\fin}\}$ if $z_0=0$.
Otherwise, it consists of the $n$ words
$\by_{\fin}-\be^{(i)}$, $1\le i\le n$,
where $e_i^{(i)}=z_0/w_i$ and
$e_j^{(i)}=0$ for $j\ne i$.

\emph{Case $s\ge3$, nonzero evaluation points.}
For odd $s$, apply Lemma~\ref{lem:grs-decoding}(i)
at the unique-decoding radius $\rho=(s-1)/2$.
For even $s$, apply Lemma~\ref{lem:grs-decoding}(ii)
at the list-decoding radius $\rho=s/2$.

\emph{Case $s\ge3$, one zero evaluation point
$\alpha_{i_0}=0$.}
Let $I:=\{1,\dots,n\}\setminus\{i_0\}$.

For candidates with $c_{i_0}=y_{i_0}$,
let $a:=y_{i_0}/v_{i_0}$.
Writing $f=a+Xg$ reduces the problem to
radius-$\rho$ decoding of $(y_i-v_i a)_{i\in I}$
in the $[n-1,k,s]_q$ code
$\operatorname{GRS}_k((\alpha_i)_{i\in I},
(v_i\alpha_i)_{i\in I})$,
to which Lemma~\ref{lem:grs-decoding} applies.
For each returned codeword $(c'_i)_{i\in I}$,
set $c_i=c'_i+v_i a$ for $i\in I$ and
$c_{i_0}=y_{i_0}$.

For candidates with $c_{i_0}\ne y_{i_0}$,
at most $\rho-1$ errors remain in the
$[n-1,k+1,s-1]_q$ code
$\operatorname{GRS}_{k+1}((\alpha_i)_{i\in I},
(v_i)_{i\in I})$,
whose unique-decoding radius is $\rho-1$.
We decode $(y_i)_{i\in I}$ using
Lemma~\ref{lem:grs-decoding}(i).
If decoding succeeds, we set
$c_{i_0}:=-w_{i_0}^{-1}\sum_{i\in I}w_i c_i$,
which is the unique value satisfying
$\sum_i w_i c_i=0$.
Retain the resulting codeword only if
$c_{i_0}\ne y_{i_0}$.

Each case uses one GRS decoding call, and the
resulting lists are disjoint.

\begin{decodingalgorithm}[!ht]
{Stage I: list decoding of $\C_{\fin}$.}{alg:stage1}
\noindent\textbf{Input:} $\by_{\fin}\in\F_q^n$.\par
\noindent\textbf{Output:}
$L_{\C_{\fin}}(\by_{\fin},\rho)$.\par
\begin{algorithmsteps}
\item Compute all codewords of
$\operatorname{GRS}_{k+1}(\ba,\bv)$
within distance $\rho$ of $\by_{\fin}$.
For $s=1,2$, use the formulas given above.
For $s\ge3$, apply Lemma~\ref{lem:grs-decoding}
directly if all evaluation points are nonzero
and use the reduction above otherwise.
\item Return those of Step~1 satisfying
$M_{s-1}(\bc)=\eta L_\ell(\bc)$.
\end{algorithmsteps}
\end{decodingalgorithm}
\FloatBarrier

\begin{lemma}
\label{prop:finite-direct}
For every $\by_{\fin}\in\F_q^n$, Algorithm~\ref{alg:stage1} computes the complete list $L_{\C_{\fin}}(\by_{\fin},\rho)$ in deterministic $O(n^2)$ field operations. Moreover,
\begin{equation*}
\bigl|L_{\C_{\fin}}(\by_{\fin},\rho)\bigr|\le
\begin{cases}
1,&s\ \text{odd},\\[1mm]
\Bigl\lfloor\dfrac{2n}{s}\Bigr\rfloor,&s\ \text{even}.
\end{cases}
\end{equation*}
\end{lemma}

\begin{proof}
The GRS decoding algorithms return all codewords
of $\operatorname{GRS}_{k+1}(\ba,\bv)$ within
distance $\rho$ of $\by_{\fin}$.
Step~2 of Algorithm~\ref{alg:stage1} retains
exactly those satisfying
$M_{s-1}(\bc)=\eta L_\ell(\bc)$.

For the list-size bound, let $\bc_1$ and $\bc_2$
be distinct codewords returned in Step~1.
For odd $s$, $d(\bc_1,\bc_2)\le2\rho<s$,
a contradiction.
For even $s=2\rho$,
\[
2\rho\le d(\bc_1,\bc_2)
\le d(\bc_1,\by_{\fin})
+d(\by_{\fin},\bc_2)\le2\rho.
\]
Thus, if the list contains at least two codewords,
all codewords lie at distance exactly $\rho$
from $\by_{\fin}$, and the supports of the
corresponding error vectors are pairwise disjoint.
Hence the list contains at most
$\lfloor n/\rho\rfloor=\lfloor2n/s\rfloor$
codewords. The bound is immediate if the list
contains at most one codeword.

Computing all $w_i$ and $\chi_{\ell,i}$ costs
$O(n^2)$ field operations, as in
Remark~\ref{rem:pcm-complexity}.
For $s=1,2$, the direct computation costs at most
$O(n^2)$ field operations.
For $s\ge3$, at most two GRS decoding calls
are required, each costing $O(n^2)$ field operations
by Lemma~\ref{lem:grs-decoding}.
The reconstruction in the case of a zero
evaluation point and the verification of
$M_{s-1}(\bc)=\eta L_\ell(\bc)$ each cost
$O(n)$ operations per candidate.
Since Step~1 returns at most $O(n)$ candidates,
the total complexity is $O(n^2)$ field operations.
\end{proof}

Once $L_{\C_{\fin}}(\by_{\fin},\rho)$ is obtained, each candidate in the punctured code can be uniquely lifted to $\C$ by recovering its two extension coordinates.

\begin{corollary}
\label{cor:stage1-lifting}
For any received word $\by=(\by_{\fin},y_{n+1},y_{n+2})\in\F_q^{n+2}$, the list
\[
L_{\C}^{\mathrm{lift}}(\by):=\{\hat\bc\in\C:d(\by_{\fin},\hat\bc_{\fin})\le\rho\}
\]
can be computed by lifting the output of Algorithm~\ref{alg:stage1} in $O(n^2)$ field operations.
In particular, if $\by=\bc+\be$ with $\bc\in\C$ and $\be=(\be_{\fin},e_{n+1},e_{n+2})$ satisfying $\wt(\be_{\fin})\le\rho$, then $\bc\in L_{\C}^{\mathrm{lift}}(\by)$.
\end{corollary}

\begin{proof}
By Lemma~\ref{prop:finite-direct}, Algorithm~\ref{alg:stage1} computes the complete list $L_{\C_{\fin}}(\by_{\fin},\rho)$ in $O(n^2)$ field operations.
For each $\bc_{\fin}=(c_1,\dots,c_n)\in
L_{\C_{\fin}}(\by_{\fin},\rho)$,
Lemma~\ref{lem:moment} gives
$f_j=L_j(\bc_{\fin})$ for $j\in\{k-2,k-1\}$.
Its unique lift is
\begin{equation*}
(c_1,\dots,c_n,\ f_{k-1},\ f_{k-2}+\delta f_{k-1})\in\C.
\end{equation*}
The coefficients $w_i\chi_{j,i}$ for $j\in\{k-2,k-1\}$ and $1\le i\le n$ can be precomputed in $O(n^2)$ field operations by synthetic division as in Remark~\ref{rem:pcm-complexity}. Each lift then costs $O(n)$ field operations. By Lemma~\ref{prop:finite-direct}, there are $O(n)$ candidates, so the total complexity is $O(n^2)$.
\end{proof}

\begin{remark}
\label{rem:stage1-radius}
The $O(n^2)$ complexity bound in
Corollary~\ref{cor:stage1-lifting} does not
extend directly to radius $\rho+1$ via the
list decoding algorithm of~\cite{zhujin2026}.
For the TGRS code in~\cite[Example~1]{zhujin2026},
increasing the decoding radius from $11$ to $12$
increases the smallest interpolation multiplicity
satisfying the condition of~\cite[Thm.~2]{zhujin2026}
from $4$ to $20$.
More generally, take $n=t^2-1$ and
$k=n-2t+1$ for an integer $t\ge3$.
Then $\rho=t-1$, and the smallest integer $m$
satisfying the condition
$(n-r)^2>nk(1+1/m)$
of~\cite[Thm.~2]{zhujin2026}
is $m=nk+1=\Theta(n^2)$
at radius $r=\rho+1$.
The complexity bound of~\cite[Thm.~3]{zhujin2026}
consequently becomes
\[
O\left(n^{1+O(1)}\log^2 n\log\log n\right),
\]
which does not establish an $O(n^2)$
complexity guarantee.
\end{remark}

\section{Reduction to the Shortened Code}
\label{sec:tail}

We now consider decoding $\C$ at radius
$\nu=\rho+1$ when none of the candidates obtained
in Stage~I lies within distance $\nu$ of the
received word.
In this section, we reduce this remaining case
to exact-weight syndrome decoding of the shortened
code.

\begin{lemma}
\label{thm:tail}
Let $\by\in\F_q^{n+2}$ and let $L_{\C}^{\mathrm{lift}}(\by)$ be the list in Corollary~\ref{cor:stage1-lifting}.
If $L_{\C}^{\mathrm{lift}}(\by)\cap B_\nu(\by)=\varnothing$, then for every $\bc\in\C\cap B_\nu(\by)$, the error vector $\be=(e_1,\dots,e_{n+2}):=\by-\bc$ satisfies
\begin{equation*}
\wt(e_1,\dots,e_n)=\nu,\qquad e_{n+1}=e_{n+2}=0.
\end{equation*}
In particular, $\C\cap B_\rho(\by)=\varnothing$.
\end{lemma}

\begin{proof}
Let $\bc\in\C\cap B_\nu(\by)$ and $\be=(e_1,\dots,e_{n+2}):=\by-\bc$.
Since $L_{\C}^{\mathrm{lift}}(\by)\cap B_\nu(\by)=\varnothing$, we have $\bc\notin L_{\C}^{\mathrm{lift}}(\by)$, and hence $d(\by_{\fin},\bc_{\fin})>\rho$ by Corollary~\ref{cor:stage1-lifting}.
It follows that
\[
\rho<d(\by_{\fin},\bc_{\fin})=\wt(e_1,\dots,e_n)\le\wt(\be)=d(\by,\bc)\le\nu=\rho+1.
\]
Integrality forces $\wt(e_1,\dots,e_n)=\wt(\be)=\nu$, whence $e_{n+1}=e_{n+2}=0$.
Moreover, since $d(\by,\bc)=\nu>\rho$ for every $\bc\in\C\cap B_\nu(\by)$, we have $\C\cap B_\rho(\by)=\varnothing$.
\end{proof}

Under the hypothesis of Lemma~\ref{thm:tail},
suppose that $\bc\in\C\cap B_\nu(\by)$
corresponds to the message polynomial $f$.
Writing $\by=(\by_{\fin},y_{n+1},y_{n+2})
=\bc+\be$ with
$\be=(\be_{\fin},e_{n+1},e_{n+2})$, we have
\[
y_{n+1}=f_{k-1},\qquad y_{n+2}=f_{k-2}+\delta f_{k-1}.
\]
We put $a:=y_{n+1}=f_{k-1}$ and $b:=y_{n+2}-\delta y_{n+1}=f_{k-2}$, and choose
\begin{equation*}
r_\ell(X):=
\begin{cases}
bX^{k-2}+aX^{k-1},&0\le\ell\le k-3,\\
b(X^{k-2}+\eta X^k)+aX^{k-1},&\ell=k-2,\\
bX^{k-2}+a(X^{k-1}+\eta X^k),&\ell=k-1.
\end{cases}
\end{equation*}
In each case, $r_\ell\in S_{k,\ell,\eta}$ and the corresponding codeword of $\C$ has extension coordinates $a$ and $b+\delta a=y_{n+2}$.
We define the received word $\by'=(y_1',\dots,y_n')$ for the shortened code by
\begin{equation*}
y_i':=y_i-v_ir_\ell(\alpha_i),\qquad1\le i\le n.
\end{equation*}
It follows that $f-r_\ell\in S_{k,\ell,\eta}$ has zero coefficients of $X^{k-1}$ and $X^{k-2}$, and
\begin{equation*}
\by'=\ev_{\ba,\bv}(f-r_\ell)+(e_1,\dots,e_n),\qquad \wt(e_1,\dots,e_n)=\nu.
\end{equation*}
For $\ell\in\{k-2,k-1\}$, the twist relation gives $[X^k](f-r_\ell)=\eta[X^\ell](f-r_\ell)=0$, so $\deg(f-r_\ell)\le k-3$ and $\by'$ is to be decoded in $\operatorname{GRS}_{k-2}(\ba,\bv)$, which has minimum distance $s+3$.
For $0\le\ell\le k-3$, $\by'$ is to be decoded in $\D_\ell$. The next lemma records the structural relationship between $\C$ and its shortened code $\D_\ell$.

\begin{lemma}
\label{lem:descendant}
For $0\le\ell\le k-3$, $\D_\ell$ is the shortening of $\C$ on coordinates $n+1,n+2$, which has parameters $[n,k-2]_q$, and satisfies
\[
d(\D_\ell)\ge d(\C).
\]
\end{lemma}

\begin{proof}
Vanishing of both extension coordinates is equivalent to $f_{k-2}=f_{k-1}=0$. For $0\le\ell\le k-3$, these are independent constraints on $S_{k,\ell,\eta}$ and leave the subspace $\PP_\ell$ of dimension $k-2$.
Every nonzero word of $\D_\ell$ extends to a word of $\C$ by appending two zeros without changing its weight, whence $d(\D_\ell)\ge d(\C)$. The Singleton bound gives $d(\D_\ell)\le s+3$.
\end{proof}

\section{Exact-Weight Syndrome Decoding at Weight \texorpdfstring{$\nu$}{nu}}
\label{sec:boundary}

By the reduction in Section~\ref{sec:tail},
when $0\le\ell\le k-3$ and none of the candidates
obtained in Stage~I lies within distance $\nu$
of the received word, it remains to solve the
exact-weight syndrome decoding problem of
Definition~\ref{def:exact-weight} for the
shortened code $\D_\ell$ at weight $\nu$.
Throughout this section, let $0\le\ell\le k-3$,
$s\ge3$, and
\begin{equation*}
\nu:=\rho+1=\Bigl\lfloor\frac{s}{2}\Bigr\rfloor+1.
\end{equation*}
Given $\by'\in\F_q^n$, we seek an error vector
$\be$ with $\wt(\be)=\nu$ and $\by'-\be\in\D_\ell$.
If no such vector exists, the decoder declares
failure.
\subsection{Parameterized Hankel system}
\label{subsec:hankel}

With $\Hm_\ell$ from Proposition~\ref{prop:pcm-desc}, write
\begin{equation*}
(z_0,\dots,z_{s-2},q_1,q_2,p_\ell)^T:=\Hm_\ell(\by')^T.
\end{equation*}
If $\by'=\bc'+\be$ with $\bc'\in\D_\ell$ and $\wt(\be)=\nu$, then $\Hm_\ell(\by')^T=\Hm_\ell\be^T$.
Let $\epsilon_i:=w_ie_i$ and define
\begin{equation*}
z_j:=\sum_{i=1}^n\epsilon_i\alpha_i^j
\quad j\ge0.
\end{equation*}
The last three rows of $\Hm_\ell$ give
\begin{equation*}
q_1=z_s-\sigma_1z_{s-1},\qquad
q_2=z_{s+1}-h_2z_{s-1},\qquad
p_\ell=z_{s-1}-\eta\sum_{i=1}^n\chi_{\ell,i}\epsilon_i.
\end{equation*}
The vector $(z_0,\dots,z_{s+1})^T$ is the syndrome of $\be$ with respect to the standard parity-check matrix of $\operatorname{GRS}_{k-2}(\ba,\bv)$. This GRS code has minimum distance $s+3$ and unique-decoding radius $\nu$. Hence, once $z_0,\dots,z_{s+1}$ are known, the recovery of $\be$ reduces to classical GRS syndrome decoding as described in Lemma~\ref{lem:grs-syndrome}.
From the above equations, $z_0,\dots,z_{s-2}$ are known, and $z_s$ and $z_{s+1}$ can be viewed as functions of $z_{s-1}$. Hence, it remains to determine $z_{s-1}$.

\begin{remark}
\label{rem:why-param}
Although $\Hm_\ell(\by')^T$ provides the $s+2$
syndrome equations above, decoding the containing
code $\operatorname{GRS}_{k+1}(\ba,\bv)$ does not
in general guarantee decoding at weight $\nu$:
\begin{enumerate}[label=(\roman*),leftmargin=1.5em,
itemsep=2pt,topsep=1pt]
\item The known syndrome components
$(z_0,\dots,z_{s-2})^T$ correspond to
$\operatorname{GRS}_{k+1}(\ba,\bv)$, which has
minimum distance $s$. Since
\[
\nu=\Bigl\lfloor\frac{s}{2}\Bigr\rfloor+1
>\Bigl\lfloor\frac{s-1}{2}\Bigr\rfloor,
\]
the radius $\nu$ exceeds the unique-decoding
radius of this GRS code, and the remaining
three equations do not directly determine
$z_{s-1}$.

\item List decoding of the containing GRS code
via the Guruswami--Sudan algorithm, as
in~\cite{zhujin2026}, guarantees decoding at
radius $\nu$ only under additional parameter
conditions, as discussed in
Remark~\ref{rem:stage1-radius}.
\end{enumerate}
This motivates introducing $z_{s-1}$ as an
unknown parameter in the Hankel system below
to decode at weight $\nu$ without assumptions
on the minimum distance or restrictions on
the code rate.
\end{remark}

We introduce an indeterminate $\xi$ in place of
$z_{s-1}$ and set $\zeta_j(\xi):=z_j$ for
$0\le j\le s-2$. Define
\begin{equation*}
\zeta_{s-1}(\xi):=\xi,\qquad
\zeta_s(\xi):=\sigma_1\xi+q_1,\qquad
\zeta_{s+1}(\xi):=h_2\xi+q_2.
\end{equation*}
All coefficients of $\zeta_j(\xi)$ are determined
by the syndrome and the code parameters.
If $\be$ is an error vector of weight $\nu$
with $\by'-\be\in\D_\ell$, then
$\zeta_j(z_{s-1})=z_j$ for $0\le j\le s+1$.

For an error $\be$ of weight $\nu$ with $\by'-\be\in\D_\ell$, let $J:=\supp\be$ and let
\begin{equation*}
\Lambda(X):=\prod_{i\in J}(X-\alpha_i)=X^\nu+\sum_{a=0}^{\nu-1}\lambda_aX^a
\end{equation*}
be its locator.
Since $\Lambda(\alpha_i)=0$ for every $i\in J$, we have $\sum_{i\in J}\epsilon_i\alpha_i^j\Lambda(\alpha_i)=0$ for $j\ge0$.
Expanding $\Lambda(\alpha_i)$ gives
\begin{equation*}
\begin{aligned}
0&=\sum_{i\in J}\epsilon_i\alpha_i^j
\left(\alpha_i^\nu+\sum_{a=0}^{\nu-1}\lambda_a\alpha_i^a\right)\\
&=\sum_{i\in J}\epsilon_i\alpha_i^{j+\nu}
+\sum_{a=0}^{\nu-1}\lambda_a\sum_{i\in J}\epsilon_i\alpha_i^{j+a}\\
&=z_{j+\nu}+\sum_{a=0}^{\nu-1}\lambda_az_{j+a}.
\end{aligned}
\end{equation*}
Taking $0\le j<\nu$ gives $\nu$ linear equations in $\lambda_0,\dots,\lambda_{\nu-1}$ involving the moments $z_0,\dots,z_{2\nu-1}$.

The use of Hankel systems in algebraic decoding dates back to Peterson's decoder for binary BCH codes~\cite{peterson1960}, which was subsequently extended to nonbinary BCH codes by Gorenstein and Zierler~\cite{gorenstein1961}.

\begin{definition}
\cite{heinig2011}
For $m\ge1$, a matrix $H=(H_{ij})_{0\le i,j<m}$
is \emph{Hankel} if $H_{ij}=h_{i+j}$ for some
sequence $h_0,\dots,h_{2m-2}$.
For $1\le r\le m$, its \emph{leading principal minor}
of order $r$ is
$\det\bigl((H_{ij})_{0\le i,j<r}\bigr)$.
\end{definition}

Replacing each $z_j$ by $\zeta_j(\xi)$ in the
recurrence above gives
\begin{equation*}
\sum_{a=0}^{\nu-1}\lambda_a\zeta_{j+a}(\xi)
=-\zeta_{j+\nu}(\xi),\qquad 0\le j<\nu.
\end{equation*}
Define
\begin{equation*}
\Hm(\xi):=(\zeta_{a+b}(\xi))_{0\le a,b<\nu},
\qquad
\bs(\xi):=(\zeta_\nu(\xi),\dots,
\zeta_{2\nu-1}(\xi))^T.
\end{equation*}
Then we obtain the parameterized linear system
\begin{equation}
\Hm(\xi)\boldsymbol\lambda=-\bs(\xi),
\qquad
\boldsymbol\lambda:=(\lambda_0,\dots,\lambda_{\nu-1})^T.
\label{eq:param-system}
\end{equation}

Unlike classical syndrome decoding, where the Hankel system is completely determined by the syndrome, both the Hankel matrix and the right-hand side of \eqref{eq:param-system} depend on the unknown parameter $\xi$. We therefore need to determine both $\xi$ and the coefficients of the error-locator polynomial.

\subsection{Construction of error-locator polynomials}
\label{subsec:locator-family}

If $\by'-\be\in\D_\ell$ with $\wt(\be)=\nu$,
then the matrix
$\Hm(z_{s-1})=(z_{a+b})_{0\le a,b<\nu}$
is nonsingular by Lemma~\ref{lem:grs-syndrome}(i).
The following result uses a low-rank perturbation
of the Hankel matrix to express the coefficients
of the error-locator polynomial as rational
functions of $\xi$ with a common denominator
of low degree.

\begin{lemma}
\label{thm:locator-family}
Let $0\le\ell\le k-3$, $s\ge3$,
$\nu=\lfloor s/2\rfloor+1$, and let
$\by'\in\F_q^n$ with associated system
\eqref{eq:param-system}.
Let $\xi_0\in\F_q$ satisfy $\det\Hm(\xi_0)\ne0$,
and set $\theta:=\xi-\xi_0$ and
\begin{equation*}
\Delta(\theta):=
\frac{\det\Hm(\xi_0+\theta)}{\det\Hm(\xi_0)}.
\end{equation*}
Then there exist $P_0,\dots,P_{\nu-1}\in\F_q[\theta]$
such that
$\widehat\Lambda_\theta(X):=
\Delta(\theta)X^\nu+
\sum_{a=0}^{\nu-1}P_a(\theta)X^a$
satisfies the following properties.
\begin{enumerate}[label=(\roman*),leftmargin=1.5em,
itemsep=1pt,topsep=1pt]
\item The degrees in $\theta$ satisfy
\[
\begin{cases}
\deg_\theta\Delta\le1,\quad
\deg_\theta\widehat\Lambda_\theta\le2,
& \text{if }s\text{ is odd},\\
\deg_\theta\Delta\le2,\quad
\deg_\theta\widehat\Lambda_\theta\le3,
& \text{if }s\text{ is even}.
\end{cases}
\]
\item For every $\beta\in\overline{\F}_q$ with
$\Delta(\beta)\ne0$, the system
$\Hm(\xi_0+\beta)\boldsymbol\lambda
=-\bs(\xi_0+\beta)$
has a unique solution over $\overline{\F}_q$ given by
\[
\lambda_a=\frac{P_a(\beta)}{\Delta(\beta)},
\qquad 0\le a<\nu.
\]
\item If $\by'-\be\in\D_\ell$ with $\wt(\be)=\nu$
and $\theta^\star:=z_{s-1}-\xi_0$,
then $\Delta(\theta^\star)\ne0$ and
\[
\widehat\Lambda_{\theta^\star}(X)
=\Delta(\theta^\star)\prod_{i\in J}(X-\alpha_i),
\qquad J=\supp\be.
\]
\end{enumerate}
\end{lemma}

\begin{proof}
Let $\bs_0:=\bs(\xi_0)$.
For $1\le j\le\nu$, let $\be_j$ be the $j$th
standard basis vector of $\F_q^\nu$.
By the definition of $\zeta_j(\xi)$, we have
\[
\zeta_j(\xi_0+\theta)-\zeta_j(\xi_0)=
\begin{cases}
0,&0\le j\le s-2,\\
\theta,&j=s-1,\\
\sigma_1\theta,&j=s,\\
h_2\theta,&j=s+1.
\end{cases}
\]
Since the largest value of $a+b$ in $\Hm(\xi)$
is $2\nu-2$, for $s=2\nu-1$ only its lower-right
entry changes by $\theta$.
For $s=2\nu-2$, the change is confined to the
lower-right $2\times2$ block and is given by
\(
\theta\begin{pmatrix}0&1\\1&\sigma_1\end{pmatrix}.
\)
Similarly, the last two entries of $\bs(\xi)$
change by $\theta,\sigma_1\theta$ for odd $s$,
and its last three entries change by
$\theta,\sigma_1\theta,h_2\theta$ for even $s$.
Hence
\[
\Hm(\xi_0+\theta)=\Hm(\xi_0)+\theta UBU^T,
\qquad
\bs(\xi_0+\theta)=\bs_0+\theta\bd,
\]
with
\begin{align*}
s=2\nu-1:\quad
&U:=\be_\nu,\quad B:=(1),\quad
\bd:=\be_{\nu-1}+\sigma_1\be_\nu,\\
s=2\nu-2:\quad
&U:=(\be_{\nu-1}\ \be_\nu),\quad
B:=\begin{pmatrix}0&1\\1&\sigma_1\end{pmatrix},
\quad
\bd:=\be_{\nu-2}+\sigma_1\be_{\nu-1}
+h_2\be_\nu.
\end{align*}
Let $r_H:=\rank(UBU^T)$.
Then $r_H=1$ for odd $s$ and $r_H=2$ for even $s$.

Let $Q,\by_0,\by_1$ solve $\Hm(\xi_0)Q=U$,
$\Hm(\xi_0)\by_0=\bs_0$, and
$\Hm(\xi_0)\by_1=\bd$.
Since $\det\Hm(\xi_0)\ne0$, the system
\eqref{eq:param-system} at $\xi=\xi_0+\theta$
has a unique solution over $\F_q(\theta)$.
The system becomes
\[
(\Hm(\xi_0)+\theta UBU^T)\boldsymbol\lambda
=-\Hm(\xi_0)(\by_0+\theta\by_1).
\]
Since $\Hm(\xi_0)Q=U$ and $\Hm(\xi_0)$
is nonsingular, we obtain
\[
\boldsymbol\lambda+
\theta QBU^T\boldsymbol\lambda
=-(\by_0+\theta\by_1).
\]
Multiplying both sides by $U^T$ on the left gives
\[
(I_{r_H}+\theta U^TQB)U^T\boldsymbol\lambda
=-U^T(\by_0+\theta\by_1).
\]
Let $R(\theta):=I_{r_H}+\theta U^TQB$.
Using $\det(I+VW)=\det(I+WV)$ for compatible
rectangular matrices $V,W$, we obtain
\[
\det\Hm(\xi_0+\theta)
=\det\Hm(\xi_0)\,\det(I_\nu+\theta QBU^T)
=\det\Hm(\xi_0)\,\det R(\theta).
\]
Hence $\Delta(\theta)=\det R(\theta)$,
$\deg_\theta\Delta\le r_H$, and $\Delta(0)=1$.

For a square matrix $M$, let $\adj(M)$ denote
its adjugate, the transpose of its cofactor
matrix, so that
$\adj(M)M=M\adj(M)=\det(M)I$.
Multiplying
$R(\theta)U^T\boldsymbol\lambda
=-U^T(\by_0+\theta\by_1)$
on the left by $\adj(R(\theta))$ yields
\[
\Delta(\theta)U^T\boldsymbol\lambda
=-\adj(R(\theta))U^T(\by_0+\theta\by_1).
\]
Multiplying
$\boldsymbol\lambda+\theta QBU^T\boldsymbol\lambda
=-(\by_0+\theta\by_1)$
by $\Delta(\theta)$ and substituting the above
identity, we obtain
\[
\Delta(\theta)\boldsymbol\lambda
=-\Delta(\theta)(\by_0+\theta\by_1)
+\theta QB\adj(R(\theta))U^T(\by_0+\theta\by_1).
\]
We define the polynomial coefficient vector
$\mathbf P(\theta)
=(P_0(\theta),\dots,P_{\nu-1}(\theta))^T$ by
\begin{equation}
\Delta(\theta)=\det R(\theta),\qquad
\mathbf P(\theta):=
-\Delta(\theta)(\by_0+\theta\by_1)
+\theta QB\adj(R(\theta))U^T(\by_0+\theta\by_1).
\label{eq:P-construction}
\end{equation}
The entries of $\adj(R(\theta))$ have degree
at most $r_H-1$.
Hence $\deg_\theta P_a\le r_H+1$ for
$0\le a<\nu$, which, together with
$\deg_\theta\Delta\le r_H$, proves~(i).

To prove~(ii), note that
\[
\Hm(\xi_0+\theta)QB
=UB+\theta UBU^TQB
=UBR(\theta).
\]
Using $R(\theta)\adj(R(\theta))
=\Delta(\theta)I_{r_H}$ and
$\Hm(\xi_0)(\by_0+\theta\by_1)
=\bs(\xi_0+\theta)$, we obtain
the polynomial identity
\begin{equation*}
\Hm(\xi_0+\theta)\mathbf P(\theta)
=-\Delta(\theta)\bs(\xi_0+\theta).
\end{equation*}
For every $\beta\in\overline{\F}_q$ with
$\Delta(\beta)\ne0$, evaluating this identity
at $\theta=\beta$ and dividing by $\Delta(\beta)$
gives the solution in~(ii).
The uniqueness follows from
$\det\Hm(\xi_0+\beta)
=\det\Hm(\xi_0)\Delta(\beta)\ne0$.

For part~(iii), Lemma~\ref{lem:grs-syndrome}(i)
gives $\det\Hm(z_{s-1})\ne0$,
and hence $\Delta(\theta^\star)\ne0$.
The coefficient vector $\boldsymbol\lambda$
of the error-locator polynomial associated
with $\be$ satisfies \eqref{eq:param-system}
at $\xi=z_{s-1}$.
By~(ii), we have
$P_a(\theta^\star)=\Delta(\theta^\star)\lambda_a$
for $0\le a<\nu$.
Consequently,
\[
\widehat\Lambda_{\theta^\star}(X)
=\Delta(\theta^\star)\prod_{i\in J}(X-\alpha_i),
\]
which proves~(iii).
\end{proof}

\begin{remark}
\label{rem:xi0}
\begin{enumerate}[label=(\roman*),leftmargin=1.5em,itemsep=2pt,topsep=1pt]
\item Since at most the last two columns of $\Hm(\xi)$
depend linearly on $\xi$, we have
$\deg_\xi\det\Hm(\xi)\le2$. Since $n\ge3$, we can choose $\xi_0$ from the evaluation set with $\det\Hm(\xi_0)\ne0$ by testing $\alpha_1,\alpha_2,\alpha_3$, unless $\det\Hm(\xi)\equiv0$. In particular, when $s$ is odd, $\deg_\xi\det\Hm(\xi)\le1$, so testing $\alpha_1,\alpha_2$ suffices.
If all trials give singular matrices, then no error vector $\be$ of weight $\nu$ with $\by'-\be\in\D_\ell$ exists, since such an error vector would give $\det\Hm(z_{s-1})\ne0$ by Lemma~\ref{lem:grs-syndrome}(i).
When a trial succeeds, $\xi_0$ need not equal $z_{s-1}$.
\item Lemma~\ref{thm:locator-family} already yields an exact-weight syndrome decoder by enumerating all $\beta\in\F_q$ with $\Delta(\beta)\ne0$ after $O(n^2)$ preprocessing. Each parameter trial then costs $O(n)$ field operations, giving a total complexity of $O(n^2+qn)=O(qn)$. The following subsection avoids enumerating the field.
\end{enumerate}
\end{remark}

\subsection{Candidate supports and parameter recovery}
\label{subsec:supports}

To avoid enumerating all $\beta\in\F_q$, we evaluate $\widehat\Lambda_\theta(X)$ at each evaluation point $\alpha_i$ and treat the result as a polynomial in $\theta$. Specifically, we define
\begin{equation*}
F_i(\theta):=\widehat\Lambda_\theta(\alpha_i),\qquad1\le i\le n.
\end{equation*}
By Lemma~\ref{thm:locator-family}(i), $\deg F_i\le2$ for odd $s$ and $\deg F_i\le3$ for even $s$.
If $\by'-\be\in\D_\ell$ with $\wt(\be)=\nu$, let $J:=\supp\be$ and $\theta^\star:=z_{s-1}-\xi_0$. By Lemma~\ref{thm:locator-family}(iii),
\begin{equation*}
F_i(\theta^\star)=\Delta(\theta^\star)\prod_{j\in J}(\alpha_i-\alpha_j).
\end{equation*}
Since $\Delta(\theta^\star)\ne0$ and the evaluation points are pairwise distinct, $F_i(\theta^\star)=0$ if and only if $i\in J$.
Consequently, $\theta-\theta^\star$ divides $\gcd_{i\in J}F_i(\theta)$ but divides none of the $F_i(\theta)$ for $i\notin J$. This motivates recovering the error support $J$ and hence the error-locator polynomial by computing gcds among the $F_i$, rather than enumerating the parameter values.

Let $I_0:=\{i:F_i\equiv0\}$ and $m_0:=|I_0|$.
For any parameter value $\beta\in\overline{\F}_q$, we define
\begin{equation*}
S(\beta):=\{i\notin I_0:F_i(\beta)=0\},\qquad J_\beta:=I_0\cup S(\beta).
\end{equation*}

For $J\subseteq\{1,\dots,n\}$ with $|J|=\nu$, write $\Lambda_J(X):=\prod_{i\in J}(X-\alpha_i)$.
Suppose $J=J_\beta$ for some $\beta$ with $\Delta(\beta)\ne0$. Then $\widehat\Lambda_\beta=\Delta(\beta)\Lambda_J$.
By Lemma~\ref{thm:locator-family}(ii), the coefficient vector of $\Lambda_J$ satisfies \eqref{eq:param-system} at $\xi=\xi_0+\beta$.
Since $0\le s-1-\nu\le\nu-1$, the system includes the equation
\[
\xi_0+\beta+\sum_{a=0}^{\nu-1}([X^a]\Lambda_J)z_{s-1-\nu+a}=0.
\]
All moments in the sum are known because their indices lie in $[0,s-2]$. Hence $\beta=\theta(J)$, where
\begin{equation}
\theta(J):=-\xi_0-\sum_{a=0}^{\nu-1}([X^a]\Lambda_J)z_{s-1-\nu+a}\in\F_q.
\label{eq:theta-J}
\end{equation}
To determine whether $J=J_\beta$ for some $\beta$
with $\Delta(\beta)\ne0$, it remains to check
$J_{\theta(J)}=J$ and $\Delta(\theta(J))\ne0$.
Before recovering the candidate supports via
polynomial gcds, we show that $I_0$ is a proper
subset of the support of any error vector satisfying
the decoding conditions.

\begin{lemma}
\label{lem:common-root}
If $\by'=\bc'+\be$ with $\bc'\in\D_\ell$ and
$\wt(\be)=\nu$, and $J=\supp\be$, then
$I_0\subsetneq J$. In particular, $m_0<\nu$.
\end{lemma}

\begin{proof}
Lemma~\ref{thm:locator-family}(iii) gives
$I_0\subseteq J$.
If $I_0=J$, then for every $\beta\in\F_q$ with
$\Delta(\beta)\ne0$, the polynomial
$\Delta(\beta)^{-1}\widehat\Lambda_\beta$
is monic of degree $\nu$ with the $\nu$ simple
roots indexed by $J$, and hence equals $\Lambda_J$.
Thus, $J_\beta=J$ and \eqref{eq:theta-J}
forces $\beta=\theta(J)$.
However, $\Delta(0)=1$ and $\deg_\theta\Delta\le2$,
so at most two field values satisfy
$\Delta(\beta)=0$.
Since $q\ge n=k+s\ge6$, at least $q-2\ge4$
values have $\Delta(\beta)\ne0$, a contradiction.
\end{proof}

In view of Lemma~\ref{lem:common-root}, we assume $m_0<\nu$ and put $h:=\nu-m_0\ge1$.
For $S\subseteq\{1,\dots,n\}\setminus I_0$ with $|S|=h$, let $a:=\min S$ and define
\begin{align*}
g_S(\theta)&:=\gcd\bigl(F_a(\theta),\ (F_i(\theta)^3)_{i\in S\setminus\{a\}}\bigr),\\
b_S(\theta)&:=\frac{g_S(\theta)}{\gcd\left(g_S(\theta),\ \prod_{j\notin I_0\cup S} F_j(\theta)^3\right)}.
\end{align*}
All gcds are monic, and an empty product is $1$.
For $S=\{a\}$, $g_S$ is the monic associate of $F_a$.
We further define
\begin{equation*}
\mathcal R:=\{(S,b_S):\ S\subseteq\{1,\dots,n\}\setminus I_0,\ |S|=h,\ \deg b_S\ge1\},
\end{equation*}
\begin{equation*}
\mathcal L:=\{(J_\beta,\beta):\ \beta\in\F_q,\ \Delta(\beta)\ne0,\ |J_\beta|=\nu\}.
\end{equation*}

Algorithm~\ref{alg:gcd} adapts the gcd-based factor-refinement technique of Frandsen~\cite[Alg.~1]{frandsen1991}, originally developed for the parallel construction of irreducible polynomials.
It computes $\mathcal R$ without the field enumeration in Remark~\ref{rem:xi0}(ii), after which Algorithm~\ref{alg:param} computes $\mathcal L$ using \eqref{eq:theta-J}.

\begin{decodingalgorithm}[!ht]
{Computing $\mathcal R$.}{alg:gcd}
\noindent\textbf{Input:} $F_1,\dots,F_n\in\F_q[\theta]$ with $\deg F_i\le3$, and $h\ge1$.\par
\noindent\textbf{Output:} $\mathcal R$.\par
\begin{algorithmsteps}
\item Set $I_0:=\{i:F_i\equiv0\}$ and $\mathcal R:=\varnothing$.
\item For each $a\notin I_0$ with $\deg F_a\ge1$, in increasing order:
  \begin{algorithmsubsteps}
  \item Initialize $\mathcal F$ with the monic associate of $F_a$.
  \item For each $j\notin I_0$, in increasing order:
    \begin{enumerate}[label=\roman*),leftmargin=1.4em,itemsep=1pt,topsep=1pt,parsep=0pt]
    \item Set $\mathcal F':=\varnothing$.
    \item For $b\in\mathcal F$, compute
$G:=\gcd(b,\,F_j(\theta)^3\bmod b)$.
If $0<\deg G<\deg b$, append $G$ and $b/G$
to $\mathcal F'$. Otherwise, append $b$ to $\mathcal F'$.
    \item Set $\mathcal F:=\mathcal F'$.
    \end{enumerate}
  \item For $b\in\mathcal F$ set $S:=\{j\notin I_0:\gcd(b,F_j)\ne1\}$. If $|S|=h$ and $a=\min S$, append $(S,b)$ to $\mathcal R$.
  \end{algorithmsubsteps}
\item Return $\mathcal R$.
\end{algorithmsteps}
\end{decodingalgorithm}

\begin{decodingalgorithm}[!ht]{Computing the parameter of each candidate support.}{alg:param}
\noindent\textbf{Input:} $\mathcal R$ with $h=\nu-|I_0|>0$, together with $I_0,\ba,s,\xi_0,z_0,\dots,z_{s-2},\Delta$.\par
\noindent\textbf{Output:} $\mathcal L$.\par
\begin{algorithmsteps}
\item Set $\mathcal L:=\varnothing$ and $\Lambda_{I_0}(X):=\prod_{i\in I_0}(X-\alpha_i)$.
\item For each $(S,b_S)\in\mathcal R$:
  \begin{algorithmsubsteps}
  \item Set $J:=I_0\cup S$, $Q_S:=\prod_{i\in S}(X-\alpha_i)$, $\Lambda_J:=\Lambda_{I_0}Q_S$.
  \item Compute $\beta:=-\xi_0-\sum_{a=0}^{\nu-1}([X^a]\Lambda_J)z_{s-1-\nu+a}$.
  \item If $b_S(\beta)=0$ and $\Delta(\beta)\ne0$, append $(J,\beta)$ to $\mathcal L$.
  \end{algorithmsubsteps}
\item Return $\mathcal L$.
\end{algorithmsteps}
\end{decodingalgorithm}
\FloatBarrier

The following lemma describes the outputs of Algorithms~\ref{alg:gcd} and~\ref{alg:param}.

\begin{lemma}
\label{lem:factor-free}
With $\widehat\Lambda_\theta$, $F_i$, $I_0$, $h$, $\mathcal R$, $\mathcal L$ as above, Algorithms~\ref{alg:gcd} and \ref{alg:param} return the elements of $\mathcal R$ and $\mathcal L$ without repetition. The following properties hold.
\begin{enumerate}[label=(\roman*),leftmargin=1.5em,itemsep=1pt,topsep=1pt]
\item For $(S,b_S)\in\mathcal R$, $\{\beta\in\overline{\F}_q:b_S(\beta)=0\}=\{\beta\in\overline{\F}_q:S(\beta)=S\}$.
\item
\begin{equation*}
h|\mathcal R|\le\sum_{i\notin I_0}\deg F_i\le
\begin{cases}
2(n-m_0),&s\text{ odd},\\
3(n-m_0),&s\text{ even}.
\end{cases}
\end{equation*}
\item For $(S,b_S)\in\mathcal R$ and $J=I_0\cup S$,
there exists $\beta\in\F_q$ with $J=J_\beta$ and
$\Delta(\beta)\ne0$ if and only if
$b_S(\theta(J))=0$ and $\Delta(\theta(J))\ne0$.
In this case, $\beta=\theta(J)$ is unique,
$(J,\theta(J))\in\mathcal L$, and
$\widehat\Lambda_{\theta(J)}
=\Delta(\theta(J))\Lambda_J$.
\item If $\by'-\be\in\D_\ell$ with $\wt(\be)=\nu$ and $J=\supp\be$, $\theta^\star=z_{s-1}-\xi_0$, then $(J,\theta^\star)\in\mathcal L$.
\end{enumerate}
\end{lemma}

\begin{proof}
(i) Let $(S,b_S)\in\mathcal R$ and
$\beta\in\overline{\F}_q$.
Let $a=\min S$ and let $\phi$ be the monic
minimal polynomial of $\beta$ over $\F_q$. If $\phi\nmid F_a$, then $b_S(\beta)\ne0$ and $a\notin S(\beta)$. Otherwise, write $\phi^e\parallel F_a$, meaning
that $\phi^e\mid F_a$ but $\phi^{e+1}\nmid F_a$. Since $1\le e\le\deg F_a\le3$, we have $\phi^e\mid F_i^3$ if and only if $\phi\mid F_i$. By the definition of $g_S$, it follows that $\phi^e\parallel g_S$ if $\phi\mid F_i$ for every $i\in S$, and $\phi\nmid g_S$ otherwise. Similarly, the denominator in the definition of $b_S$ removes the entire factor $\phi^e$ if $\phi\mid F_j$ for some $j\notin I_0\cup S$. Consequently, $\phi\mid b_S$ if and only if $\{i\notin I_0:\phi\mid F_i\}=S$.
Since $\phi\mid F_i$ if and only if $F_i(\beta)=0$, this proves (i).

In Algorithm~\ref{alg:gcd}, replacing $b$ by $G$ and $b/G$ whenever $0<\deg G<\deg b$ separates the irreducible factors of $b$ according to whether they divide $F_j$, keeping their powers intact by the same argument. The final list therefore contains one factor for each distinct set $S(\beta)$ attained by a root of $F_a$. By (i) and the multiplicity calculation above, this factor is $b_S$ when $a=\min S$. The conditions $|S|=h$ and $a=\min S$ ensure that every pair $(S,b_S)\in\mathcal R$ is returned exactly once.

(ii) Choose a root $\beta_S\in\overline{\F}_q$ of $b_S$ for each $(S,b_S)\in\mathcal R$. By (i), $S(\beta_S)=S$, so distinct sets $S$ give distinct roots $\beta_S$. For each $i\notin I_0$, every $\beta_S$ with $i\in S$ is a root of $F_i$. Hence the number of pairs $(S,b_S)\in\mathcal R$ with $i\in S$ is at most $\deg F_i$, and
\[
h|\mathcal R|=\sum_{(S,b_S)\in\mathcal R}|S|
=\sum_{i\notin I_0}\#\{(S,b_S)\in\mathcal R:i\in S\}
\le\sum_{i\notin I_0}\deg F_i,
\]
and Lemma~\ref{thm:locator-family}(i) gives the bound in (ii).

(iii) If $J_\beta=J$ and $\Delta(\beta)\ne0$,
then \eqref{eq:theta-J} gives $\beta=\theta(J)$
and (i) gives $b_S(\theta(J))=0$.
Conversely, if $b_S(\theta(J))=0$ and
$\Delta(\theta(J))\ne0$, then (i) gives
$J_{\theta(J)}=J$.
Since $\widehat\Lambda_{\theta(J)}$ has degree
$\nu$, leading coefficient $\Delta(\theta(J))$,
and the $\nu$ distinct roots $\alpha_i$ for
$i\in J$, we have
\[
\widehat\Lambda_{\theta(J)}
=\Delta(\theta(J))\Lambda_J.
\]
Algorithm~\ref{alg:param} therefore retains the pair.
Every $(J_\beta,\beta)\in\mathcal L$ arises this way
with $S=S(\beta)$, $(\theta-\beta)\mid b_S$, and
$\beta=\theta(J_\beta)$.
Distinct sets $S$ give distinct supports,
and each support has at most one parameter.

(iv) Under the hypothesis, Lemma~\ref{thm:locator-family}(iii) gives $J_{\theta^\star}=J$ and $\Delta(\theta^\star)\ne0$. Lemma~\ref{lem:common-root} gives $m_0<\nu$. Hence $(J,\theta^\star)\in\mathcal L$, and it is returned by (iii).
\end{proof}

\subsection{Error values and verification}
\label{subsec:error-values}

For each pair $(J,\beta)\in\mathcal L$,
we recover the error values and verify whether
the resulting error vector is valid and has
weight $\nu$. Recall that in classical syndrome decoding, the error-evaluator polynomial associated with the locator $\Lambda(X)=\prod_{i\in J}(X-\alpha_i)$ and weighted error values $\epsilon_i$ is
\begin{equation*}
\Omega(X):=\sum_{i\in J}\epsilon_i\frac{\Lambda(X)}{X-\alpha_i}.
\end{equation*}
Expanding at infinity gives
\begin{equation*}
\frac{\Omega(X)}{\Lambda(X)}=\sum_{i\in J}\frac{\epsilon_i}{X-\alpha_i}=\sum_{m\ge0}z_mX^{-m-1}.
\end{equation*}
Thus, $\Omega$ is the polynomial part of
$\Lambda(X)\sum_{m=0}^{\nu-1}z_mX^{-m-1}$,
and $\epsilon_i=\Omega(\alpha_i)/\Lambda'(\alpha_i)$
for $i\in J$ (see Lemma~\ref{lem:grs-syndrome}(ii)).
Replacing $\Lambda$ by $\widehat\Lambda_\theta$ in this polynomial-part formula gives
\begin{equation*}
\widehat\Omega_\theta(X):=\sum_{m=0}^{\nu-1}\Bigl(\Delta(\theta)z_m+\sum_{a=1}^mP_{\nu-a}(\theta)z_{m-a}\Bigr)X^{\nu-1-m},
\end{equation*}
whose moments $z_0,\dots,z_{\nu-1}$ are known because $\nu-1\le s-2$.
For $(J,\beta)\in\mathcal L$, $\widehat\Lambda_\beta=\Delta(\beta)\Lambda_J$ with $|J|=\nu$ and $\Delta(\beta)\ne0$, so
\begin{equation*}
\partial_X\widehat\Lambda_\beta(\alpha_i)
=\Delta(\beta)\prod_{j\in J\setminus\{i\}}
(\alpha_i-\alpha_j)\ne0,\qquad i\in J.
\end{equation*}
We define $\be(\beta):=(e_1(\beta),\dots,e_n(\beta))$
as follows. For $i\in J$, let
\begin{equation*}
\epsilon_i(\beta):=
\frac{\widehat\Omega_\beta(\alpha_i)}
{\partial_X\widehat\Lambda_\beta(\alpha_i)},
\qquad
e_i(\beta):=\frac{\epsilon_i(\beta)}{w_i}.
\end{equation*}
For $i\notin J$, set $e_i(\beta):=0$.
Then Lemma~\ref{lem:grs-syndrome}(ii) and Lemma~\ref{thm:locator-family}(ii) give
\begin{equation}
\sum_{i\in J}\epsilon_i(\beta)\alpha_i^j=\zeta_j(\xi_0+\beta),\qquad0\le j\le2\nu-1.
\label{eq:recovered-moments}
\end{equation}
Thus, the recovered error vector satisfies the first
$s-1$ parity-check equations and the equation for $q_1$.
If $s$ is even, it also satisfies the equation for $q_2$,
since $s+1=2\nu-1$.
The remaining equations to be checked are
\begin{equation}
\begin{aligned}
p_\ell&=\xi_0+\beta
-\eta\sum_{i\in J}\chi_{\ell,i}\epsilon_i(\beta),
\qquad
q_2=\sum_{i\in J}\epsilon_i(\beta)\alpha_i^{s+1}
-h_2(\xi_0+\beta),
\ \text{if }s\text{ is odd}.
\end{aligned}
\label{eq:final-checks}
\end{equation}
In both cases, we also check that $\wt(\be(\beta))=\nu$.

Let $G_i(\theta):=\partial_X\widehat\Lambda_\theta(\alpha_i)$ and $E_i(\theta):=\widehat\Omega_\theta(\alpha_i)$. All determinant tests and linear solves use the structured procedure of Proposition~\ref{prop:hankel-structured}. Combining the above steps yields Algorithm~\ref{alg:boundary}.

\begin{decodingalgorithm}[!ht]
{Exact-weight syndrome decoding of $\D_\ell$ at
weight $\nu$.}{alg:boundary}
\noindent\textbf{Input:} $\by'\in\F_q^n$ and the
fixed code $\D_\ell$, $s\ge3$,
$\nu=\lfloor s/2\rfloor+1$.\par
\noindent\textbf{Output:} A codeword $\hat\bc'\in\D_\ell$
with $d(\by',\hat\bc')=\nu$ if one exists,
and $\fail$ otherwise.\par
\begin{algorithmsteps}

\item Compute the syndrome $\Hm_\ell(\by')^T$,
the polynomials $\zeta_0,\dots,\zeta_{s+1}$,
the Hankel matrix $\Hm(\xi)$, and the vector
$\bs(\xi)$ as in Subsection~\ref{subsec:hankel}.

\item Test $\xi=\alpha_1,\alpha_2$ if $s$ is odd
and $\xi=\alpha_1,\alpha_2,\alpha_3$ if $s$ is even.
Let $\xi_0$ be the first value with
$\det\Hm(\xi_0)\ne0$.
If no such value is found, return $\fail$.

\item Compute $\Delta$ and $P_0,\dots,P_{\nu-1}$
by \eqref{eq:P-construction}, and then compute
$\widehat\Lambda_\theta$ and $\widehat\Omega_\theta$.
Precompute $F_i(\theta),G_i(\theta),E_i(\theta)$ for $1\le i\le n$.

\item Set $I_0:=\{i:F_i\equiv0\}$ and $m_0:=|I_0|$.
If $m_0\ge\nu$, return $\fail$.
Otherwise, set $h:=\nu-m_0$.

\item Run Algorithm~\ref{alg:gcd} on
$F_1,\dots,F_n,h$ to obtain $\mathcal R$,
then Algorithm~\ref{alg:param} to obtain $\mathcal L$.

\item For each $(J,\beta)\in\mathcal L$,
set $\epsilon_i:=E_i(\beta)/G_i(\beta)$ and
$e_i:=\epsilon_i/w_i$ for $i\in J$,
and set $e_i:=0$ elsewhere.
If $\wt(\be)=\nu$ and the applicable equations
in \eqref{eq:final-checks} hold, return $\by'-\be$.

\item Return $\fail$.

\end{algorithmsteps}
\end{decodingalgorithm}
\FloatBarrier

\begin{theorem}
\label{thm:boundary}
Let $0\le\ell\le k-3$, $s\ge3$, and $\nu=\lfloor s/2\rfloor+1$.
Algorithm~\ref{alg:boundary} solves the exact-weight syndrome decoding problem for $\D_\ell$ at weight $\nu$ in $O(n^2)$ field operations.
\end{theorem}

\begin{proof}
We first verify that every codeword returned by Algorithm~\ref{alg:boundary} is valid. For any pair $(J,\beta)\in\mathcal L$ accepted in Step~6 of Algorithm~\ref{alg:boundary}, the identities~\eqref{eq:recovered-moments} and \eqref{eq:final-checks} give $\Hm_\ell\be(\beta)^T=\Hm_\ell(\by')^T$, and hence $\by'-\be(\beta)\in\ker\Hm_\ell=\D_\ell$, while the weight test gives $d(\by',\by'-\be(\beta))=\wt(\be(\beta))=\nu$.

Conversely, suppose $\by'=\bc^\star+\be^\star$
with $\bc^\star\in\D_\ell$ and $\wt(\be^\star)=\nu$,
and let
$z_{s-1}:=\sum_{i=1}^n w_i e_i^\star\alpha_i^{s-1}$
and $J:=\supp\be^\star$.
Lemma~\ref{lem:grs-syndrome}(i) gives
$\det\Hm(z_{s-1})\ne0$, so by
Remark~\ref{rem:xi0} a value $\xi_0$ with
$\det\Hm(\xi_0)\ne0$ is found in Step~2 of
Algorithm~\ref{alg:boundary}.
Set $\theta^\star:=z_{s-1}-\xi_0$.
By Lemmas~\ref{thm:locator-family}(iii),
\ref{lem:common-root}, and
\ref{lem:factor-free}(iv), we have
$m_0<\nu$, $\Delta(\theta^\star)\ne0$, and
$(J,\theta^\star)\in\mathcal L$.
By Lemma~\ref{thm:locator-family}(iii) and
the definition of $\widehat\Omega_\theta$,
$(\widehat\Lambda_{\theta^\star},
\widehat\Omega_{\theta^\star})
=\Delta(\theta^\star)(\Lambda,\Omega)$,
so the error-value formula gives
$\epsilon_i(\theta^\star)
=\Omega(\alpha_i)/\Lambda'(\alpha_i)
=w_ie_i^\star$ for $i\in J$.
All tests in Step~6 of Algorithm~\ref{alg:boundary}
are satisfied for $(J,\theta^\star)$.
Thus, the algorithm returns $\bc^\star$
or another valid codeword found earlier.

Finally, we analyze the computational complexity of Algorithm~\ref{alg:boundary} step by step.

In Step~1, constructing $\Hm_\ell$ (along with the scalars $w_i,\chi_{\ell,i},\sigma_1,\sigma_2,h_2$ and powers $\alpha_i^{s+1}$) and computing the syndrome $\Hm_\ell(\by')^T$ cost $O(n^2)$ field operations by Remark~\ref{rem:pcm-complexity}, after which forming $\zeta_0,\dots,\zeta_{s+1}$, $\Hm(\xi)$, and $\bs(\xi)$ takes $O(\nu^2)=O(n^2)$ operations.

In Step~2, since $2\nu\le s+2\le n-1<q$, Proposition~\ref{prop:hankel-structured} bounds each of the at most three determinant trials on the $\nu\times\nu$ Hankel matrix $\Hm(\xi)$ by $O(\nu^2)$ operations.

In Step~3, solving $\Hm(\xi_0)Q=U$, $\Hm(\xi_0)\by_0=\bs_0$, and $\Hm(\xi_0)\by_1=\bd$ requires $r_H+2\le4$ linear solves with the same $\nu\times\nu$ Hankel matrix, costing $O(\nu^2)$ operations by Proposition~\ref{prop:hankel-structured}. Since $R(\theta)$ has order $r_H\le2$ and $\deg_\theta\Delta\le2$, computing $\Delta$, $P_0,\dots,P_{\nu-1}$ by \eqref{eq:P-construction}, and $\partial_X\widehat\Lambda_\theta$ takes $O(\nu)$ operations, while computing $\widehat\Omega_\theta$ from its coefficient formula takes $O(\nu^2)$ operations. Viewing $\widehat\Lambda_\theta$, $\partial_X\widehat\Lambda_\theta$, and $\widehat\Omega_\theta$ as polynomials in $\theta$ of degree at most $3$ with $X$-polynomial coefficients of degree at most $\nu$, evaluating these coefficients at $\alpha_1,\dots,\alpha_n$ by Horner's rule yields all $F_i,G_i,E_i$ in $O(n\nu)$ operations.  Thus Step~3 costs $O(\nu^2+n\nu)$ operations.

In Step~4, testing $F_i\equiv0$ for $1\le i\le n$ takes $O(n)$ operations.

In Step~5, for each $a\notin I_0$ with $\deg F_a\ge1$
in Algorithm~\ref{alg:gcd}, the factors in $\mathcal F$
have total degree $\deg F_a\le3$.
Thus, each inner iteration over $j\notin I_0$
requires $O(1)$ field operations.
Computing the sets $S$ in Step~2(c) of
Algorithm~\ref{alg:gcd} also costs $O(n)$ operations
per index $a$, since $\mathcal F$ contains
at most three factors.
Hence Algorithm~\ref{alg:gcd} costs $O(n^2)$ operations.
In Algorithm~\ref{alg:param}, expanding $\Lambda_{I_0}$
takes $O(m_0^2)$ operations.
For each $(S,b_S)\in\mathcal R$, computing $Q_S$
and $\Lambda_J=\Lambda_{I_0}Q_S$ costs
$O(h^2+m_0h)=O(h\nu)$ operations since $m_0+h=\nu$,
and computing $\beta$ and testing $b_S(\beta)=0$
and $\Delta(\beta)\ne0$ cost $O(\nu)$ operations,
giving $O(m_0^2+h|\mathcal R|\nu)$ operations.

In Step~6, for each $(J,\beta)\in\mathcal L$,
evaluating $\epsilon_i=E_i(\beta)/G_i(\beta)$
and $e_i=\epsilon_i/w_i$ for $i\in J$ takes
$O(\nu)$ operations.
Since $|J|=\nu$ and $e_i=0$ for $i\notin J$,
the weight test only requires checking whether
all $e_i$ for $i\in J$ are nonzero.
Checking \eqref{eq:final-checks} using the precomputed
$\chi_{\ell,i}$ and $\alpha_i^{s+1}$ also takes
$O(\nu)$ operations.
The length-$n$ output $\by'-\be$ is formed only
once if decoding succeeds, at a cost of $O(n)$
operations.
Thus, Step~6 costs $O(|\mathcal L|\nu+n)$ operations.
Combining the above bounds, the total complexity is
\[
\underbrace{O(n^2)}_{\text{Step~1}}
+\underbrace{O(\nu^2)}_{\text{Step~2}}
+\underbrace{O(\nu^2+n\nu)}_{\text{Step~3}}
+\underbrace{O(n)}_{\text{Step~4}}
+\underbrace{O(n^2+m_0^2+h|\mathcal R|\nu)}_{\text{Step~5}}
+\underbrace{O(|\mathcal L|\nu+n)}_{\text{Step~6}}
=O(n^2),
\]
since $m_0<\nu\le n$, $h\ge1$, and $|\mathcal L|\le|\mathcal R|\le h|\mathcal R|\le3n$ by Lemma~\ref{lem:factor-free}(ii).
\end{proof}

\begin{corollary}
\label{cor:boundary-classical}
If $d(\D_\ell)>2\nu$, the codeword returned by Algorithm~\ref{alg:boundary}, whenever it exists, is the unique codeword within distance $\nu$ of $\by'$. If additionally $d(\by',\D_\ell)>\nu-1$, the algorithm solves the bounded-distance decoding problem at radius $\nu$.
\end{corollary}

\begin{proof}
Two codewords within distance $\nu$ of $\by'$ satisfy $d(\bc_1,\bc_2)\le2\nu<d(\D_\ell)$, so they coincide. Under the additional hypothesis, every codeword within distance $\nu$ is at distance exactly $\nu$. The result follows from Theorem~\ref{thm:boundary}.
\end{proof}

\section{Decoding of Single-Twist TGRS Codes}
\label{sec:tgrs}

\subsection{High-rate cases}
\label{subsec:small}

Section~\ref{sec:boundary} treated the case $s\ge3$.
For the remaining cases $s\in\{1,2\}$,
we have $\rho=s-1\in\{0,1\}$ and $\nu=s\le2$.
Thus, any weight-$\nu$ error affects at most two
coordinates. Under the assumption
$\D_\ell\cap B_\rho(\by')=\varnothing$,
exact-weight syndrome decoding reduces to checking
all $\binom{n}{\nu}$ candidate supports directly.

\begin{proposition}
\label{prop:small-s}
Let $0\le\ell\le k-3$, $s\in\{1,2\}$, $\rho:=s-1$, and $\nu:=s$.
Suppose $\by'\in\F_q^n$ satisfies $\D_\ell\cap B_\rho(\by')=\varnothing$, and let $\mathbf s:=\Hm_\ell(\by')^T$.
For each subset $J\subseteq\{1,\dots,n\}$ with $|J|=\nu$, let $H_J\in\F_q^{(s+2)\times\nu}$ denote the submatrix of $\Hm_\ell$ consisting of the columns indexed by $J$.
Then:
\begin{enumerate}[label=(\roman*),leftmargin=1.5em,itemsep=1pt,topsep=1pt]
\item There exists $\bc'\in\D_\ell$ with $d(\by',\bc')=\nu$ if and only if some $J$ with $|J|=\nu$ satisfies $\rank H_J=\nu$ and $H_J\be_J^T=\mathbf s$ for a vector $\be_J\in(\F_q^*)^\nu$. In that case, $\be_J$ is uniquely determined by $J$, and extending $\be_J$ by zeros outside $J$ to $\be\in\F_q^n$ gives $\bc':=\by'-\be\in\D_\ell$ with $d(\by',\bc')=\nu$.
\item Testing all $\binom{n}{\nu}$ subsets $J$ of size $\nu$ solves the exact-weight syndrome decoding problem for $\D_\ell$ at weight $\nu$ in $O(n^2)$ field operations.
\end{enumerate}
\end{proposition}

\begin{proof}
(i) Suppose $J\subseteq\{1,\dots,n\}$ has size $\nu$, $\rank H_J=\nu$, and $H_J\be_J^T=\mathbf s$ for some $\be_J\in(\F_q^*)^\nu$. Since $H_J$ has full column rank, $\be_J$ is unique. Letting $\be\in\F_q^n$ agree with $\be_J$ on $J$ and vanish outside $J$, we have $\wt(\be)=\nu$ and $\Hm_\ell\be^T=H_J\be_J^T=\mathbf s=\Hm_\ell(\by')^T$. Hence $\bc':=\by'-\be\in\ker\Hm_\ell=\D_\ell$ by Proposition~\ref{prop:pcm-desc}, and $d(\by',\bc')=\wt(\be)=\nu$.

Conversely, suppose $\bc'\in\D_\ell$ satisfies $d(\by',\bc')=\nu$, and let $\be:=\by'-\bc'$ and $J:=\supp\be$. Then $|J|=\nu$, the restriction $\be_J$ of $\be$ to $J$ lies in $(\F_q^*)^\nu$, and $H_J\be_J^T=\Hm_\ell\be^T=\mathbf s$. If $\rank H_J<\nu$, then $\mathbf s\in\operatorname{col}(H_J)$ is a linear combination of at most $\rank H_J\le\nu-1=\rho$ columns of $H_J$. Extending those coefficients by zeros yields $\tilde\be\in\F_q^n$ with $\wt(\tilde\be)\le\rho$ and $\Hm_\ell\tilde\be^T=\mathbf s=\Hm_\ell(\by')^T$, so $\by'-\tilde\be\in\D_\ell\cap B_\rho(\by')$, contradicting $\D_\ell\cap B_\rho(\by')=\varnothing$. Thus $\rank H_J=\nu$.

(ii) By Remark~\ref{rem:pcm-complexity}, computing $\Hm_\ell$ and $\mathbf s=\Hm_\ell(\by')^T$ takes $O(n^2)$ field operations. There are $\binom{n}{\nu}=O(n^2)$ subsets $J$ of size $\nu\in\{1,2\}$. For each $J$, the matrix $H_J$ has at most four rows and two columns, so testing $\rank H_J=\nu$, solving $H_J\be_J^T=\mathbf s$, and checking $\be_J\in(\F_q^*)^\nu$ take $O(1)$ operations. By (i), this procedure finds a codeword at distance $\nu$ whenever one exists, and declares failure otherwise, in $O(n^2)$ field operations.
\end{proof}

\subsection{Bounded-distance decoding}

Let $\D=\D_{K,\ell}(\ba,\bv,\eta)$ be the
$[n,K]_q$ TGRS code in Definition~\ref{def:tgrs}.
We set $k:=K+2$, $s:=n-k$,
$\rho:=\lfloor s/2\rfloor$, and $\nu:=\rho+1$.
Then $\D=\D_\ell$ by Definition~\ref{def:tgrs}.
With $\C_{\fin}:=\ev_{\ba,\bv}(S_{k,\ell,\eta})$,
the preceding decoding results apply directly,
yielding Algorithm~\ref{alg:tgrs}.

\begin{decodingalgorithm}[!ht]
{Bounded-distance decoding of $\D$ at radius $r$.}{alg:tgrs}
\noindent\textbf{Input:} $\by\in\F_q^n$,
$0\le r\le\nu$.\par
\noindent\textbf{Output:} $\hat\bc\in\D$ with
$d(\by,\hat\bc)=d(\by,\D)$ if $d(\by,\D)\le r$,
and $\fail$ otherwise.\par
\begin{algorithmsteps}
\item Compute $L_{\C_{\fin}}(\by,\rho)$ by
Algorithm~\ref{alg:stage1}.
Precompute $w_i\chi_{j,i}$ for $j\in\{k-2,k-1\}$ and
$1\le i\le n$, and retain only those codewords $\bc$
satisfying $L_{k-2}(\bc)=L_{k-1}(\bc)=0$.
This gives the complete radius-$\rho$ list $L_{\D}(\by,\rho)$.

\item If some element of $L_{\D}(\by,\rho)$ lies at
distance at most $r$, return one of minimum
distance to $\by$.
Use a fixed order to break ties.

\item If $r\le\rho$, return $\fail$.

\item If $s\ge3$, return the output of
Algorithm~\ref{alg:boundary} on $\by$.
If $s\in\{1,2\}$, enumerate the subsets $J$ of size $\nu$
as in Proposition~\ref{prop:small-s} for $\by$ and
return a valid codeword if found,
or $\fail$ otherwise.
\end{algorithmsteps}
\end{decodingalgorithm}
\FloatBarrier

\begin{proposition}
\label{prop:tgrs-nearest}
For every $\by\in\F_q^n$ and every $0\le r\le\nu$, Algorithm~\ref{alg:tgrs} returns a nearest codeword $\hat\bc\in\D$ to $\by$ if $d(\by,\D)\le r$, and $\fail$ otherwise, in deterministic $O(n^2)$ field operations.
\end{proposition}

\begin{proof}
By Lemma~\ref{prop:finite-direct}, $L_{\C_{\fin}}(\by,\rho)=\C_{\fin}\cap B_\rho(\by)$. Filtering by $L_{k-2}(\bc)=L_{k-1}(\bc)=0$ via Lemma~\ref{lem:moment} retains precisely the codewords of $\D_\ell=\D$ within distance $\rho$ of $\by$, so Step~1 of Algorithm~\ref{alg:tgrs} computes $L_{\D}(\by,\rho)=\D\cap B_\rho(\by)$.

Every codeword in $\D\setminus L_{\D}(\by,\rho)$ has distance at least $\rho+1=\nu\ge r$ from $\by$, whereas every element of $L_{\D}(\by,\rho)\cap B_r(\by)$ has distance at most $\min\{\rho,r\}$ from $\by$. Hence, whenever $L_{\D}(\by,\rho)\cap B_r(\by)\ne\varnothing$, Step~2 of Algorithm~\ref{alg:tgrs} returns a codeword of minimum distance in $L_{\D}(\by,\rho)\cap B_r(\by)$, which is a nearest codeword in $\D$ to $\by$.

Now suppose Step~2 does not return a codeword, so $L_{\D}(\by,\rho)\cap B_r(\by)=\varnothing$. If $r\le\rho$, then $B_r(\by)\subseteq B_\rho(\by)$, whence $\D\cap B_r(\by)=L_{\D}(\by,\rho)\cap B_r(\by)=\varnothing$, and returning $\fail$ in Step~3 is correct. If $r=\nu$, then $B_\rho(\by)\subseteq B_\nu(\by)$ implies $\D\cap B_\rho(\by)=L_{\D}(\by,\rho)=\varnothing$. Thus every codeword in $\D\cap B_\nu(\by)$ lies at distance exactly $\nu$ from $\by$ and is therefore nearest to $\by$. In Step~4 of Algorithm~\ref{alg:tgrs}, Theorem~\ref{thm:boundary} for $s\ge3$ and Proposition~\ref{prop:small-s} for $s\in\{1,2\}$ guarantee that a codeword at distance $\nu$ from $\by$ is returned whenever one exists, and $\fail$ otherwise.

Finally, we bound the computational complexity. In Step~1, computing $L_{\C_{\fin}}(\by,\rho)$ takes $O(n^2)$ field operations and produces $O(n)$ candidates by Lemma~\ref{prop:finite-direct}. Precomputing $w_i\chi_{j,i}$ for $j\in\{k-2,k-1\}$ and $1\le i\le n$ takes $O(n^2)$ operations as in the proof of Corollary~\ref{cor:stage1-lifting}, and checking $L_{k-2}(\bc)=L_{k-1}(\bc)=0$ takes $O(n)$ operations per candidate, giving $O(n^2)$ operations in total. In Step~2, computing $d(\by,\hat\bc)$ for the $O(n)$ codewords in $L_{\D}(\by,\rho)$ takes $O(n^2)$ operations. In Step~4, exact-weight syndrome decoding at weight $\nu$ takes $O(n^2)$ operations by Theorem~\ref{thm:boundary} for $s\ge3$ and Proposition~\ref{prop:small-s} for $s\in\{1,2\}$. Hence Algorithm~\ref{alg:tgrs} runs in $O(n^2)$ field operations.
\end{proof}

\begin{corollary}
\label{cor:tgrs-bdd}
Suppose $\D$ is MDS or AMDS, and let $\tau:=\lfloor (d(\D)-1)/2\rfloor\in\{\rho,\nu\}$.
\begin{enumerate}[label=(\roman*),leftmargin=1.6em,itemsep=1pt,topsep=1pt]
\item Running Algorithm~\ref{alg:tgrs} with $r=\nu$ returns the unique codeword $\bc\in\D$ with $d(\by,\bc)\le\tau$ whenever $d(\by,\D)\le\tau$, returns a nearest codeword at distance $\nu$ when $\tau<d(\by,\D)\le\nu$, and returns $\fail$ when $d(\by,\D)>\nu$.
\item If $d(\D)$ is known, running Algorithm~\ref{alg:tgrs} with $r=\tau$ returns the unique codeword within distance $\tau$ of $\by$ when $d(\by,\D)\le\tau$ and $\fail$ otherwise, thus providing a unique decoding algorithm for $\D$ at radius $\tau$ as in Definition~\ref{def:contracts}(ii).
\end{enumerate}
\end{corollary}

\begin{proof}
Since $\D$ is MDS or AMDS, we have $d(\D)\in\{s+2,s+3\}$, so $2\tau<d(\D)$ and $\tau\in\{\rho,\nu\}$.
By Proposition~\ref{prop:tgrs-nearest}, running Algorithm~\ref{alg:tgrs} with $r\in\{\tau,\nu\}$ returns a nearest codeword $\hat\bc\in\D$ to $\by$ whenever $d(\by,\D)\le r$, and $\fail$ when $d(\by,\D)>r$.
If $d(\by,\D)\le\tau$ with $\bc\in\D$ satisfying $d(\by,\bc)\le\tau$, then $d(\by,\hat\bc)\le d(\by,\bc)\le\tau$, and hence $d(\bc,\hat\bc)\le2\tau<d(\D)$, forcing $\hat\bc=\bc$.
For $r=\nu$, when $\tau<d(\by,\D)\le\nu$, we have $d(\by,\D)=\nu$ since $\tau\ge\rho=\nu-1$, so Algorithm~\ref{alg:tgrs} returns a nearest codeword at distance $\nu$. When $d(\by,\D)>\nu$, it returns $\fail$. This proves~(i).
For $r=\tau$, Algorithm~\ref{alg:tgrs} returns the unique codeword in $\D\cap B_\tau(\by)$ if $d(\by,\D)\le\tau$ and $\fail$ if $d(\by,\D)>\tau$, which yields~(ii).
\end{proof}

\section{Decoding of TGRL Codes}
\label{sec:main}

Let $\C=\C_{k,\ell}(\ba,\bv,\eta,\delta)$ be the TGRL code in Definition~\ref{def:trl}. Combining the Stage~I list decoder of Section~\ref{sec:stage1}, the shortening reduction of Section~\ref{sec:tail}, and the Stage~II exact-weight syndrome decoders of Sections~\ref{sec:boundary} and~\ref{sec:tgrs} gives Algorithm~\ref{alg:complete-trl}.

\begin{decodingalgorithm}[!ht]{Bounded-distance decoding of $\C$ at radius $r$.}{alg:complete-trl}
\noindent\textbf{Input:} $\by\in\F_q^{n+2}$, $0\le r\le\nu$.\par
\noindent\textbf{Output:} $\hat\bc\in\C$ with $d(\by,\hat\bc)=d(\by,\C)$ if $d(\by,\C)\le r$, and $\fail$ otherwise.\par
\begin{algorithmsteps}
\item Compute $L_{\C_{\fin}}(\by_{\fin},\rho)$ by Algorithm~\ref{alg:stage1}.
\item Precompute $w_i\chi_{j,i}$ for $j\in\{k-2,k-1\}$ and $1\le i\le n$.
For each $\hat\bc_{\fin}=(\hat c_1,\dots,\hat c_n)$ in the list, compute $\hat a:=L_{k-1}(\hat\bc_{\fin})$, $\hat b:=L_{k-2}(\hat\bc_{\fin})$ and set $\hat\bc:=(\hat c_1,\dots,\hat c_n,\hat a,\hat b+\delta\hat a)$.
If any of these codewords satisfies $d(\by,\hat\bc)\le r$,
return one of minimum distance to $\by$.
Use a fixed order to break ties.
\item If $r\le\rho$, return $\fail$.
\item Set $a:=y_{n+1}$, $b:=y_{n+2}-\delta y_{n+1}$, form $r_\ell$ as in Section~\ref{sec:tail}, and $\by':=(y_i-v_ir_\ell(\alpha_i))_{i=1}^n$.
\item Decode $\by'$ as follows. For $\ell\in\{k-2,k-1\}$, use decoding in $\operatorname{GRS}_{k-2}(\ba,\bv)$ at radius $\nu$ (Lemma~\ref{lem:grs-decoding}(i)). For $0\le\ell\le k-3$ and $s\ge3$, use Algorithm~\ref{alg:boundary}. For $0\le\ell\le k-3$ and $s\in\{1,2\}$, enumerate the subsets $J$ of size $\nu$ as in Proposition~\ref{prop:small-s}. If the decoder returns $\fail$, return $\fail$. Otherwise, denote its output by $\hat\bc'$.
\item Return
\[
\hat\bc=
\bigl((\hat c_i'+v_ir_\ell(\alpha_i))_{i=1}^n,\,
a,\,b+\delta a\bigr).
\]
\end{algorithmsteps}
\end{decodingalgorithm}
\FloatBarrier

We now establish the correctness and complexity of Algorithms~\ref{alg:tgrs} and~\ref{alg:complete-trl}.

\begin{theorem}
\label{thm:main}
The following decoding problems can be solved in deterministic $O(n^2)$ field operations:
\begin{enumerate}[label=(\roman*),leftmargin=1.8em,itemsep=1pt,topsep=1pt]
\item Bounded-distance decoding of the $[n,K]_q$ single-twist TGRS code with twist parameter three $\D=\D_{K,\ell}(\ba,\bv,\eta)$, where $K\ge1$, $K+2<n\le q$, and $0\le\ell<K$, at any radius $0\le r\le\lfloor(n-K)/2\rfloor$, via Algorithm~\ref{alg:tgrs}.
\item Bounded-distance decoding of the $[n+2,k]_q$ single-twist TGRL code $\C=\C_{k,\ell}(\ba,\bv,\eta,\delta)$, where $3\le k<n\le q$ and $0\le\ell\le k-1$, at any radius $0\le r\le\lfloor(n+2-k)/2\rfloor$, via Algorithm~\ref{alg:complete-trl}.
\end{enumerate}
In both cases, whenever a codeword exists within distance $r$ of the received word, the returned codeword is a nearest codeword.
\end{theorem}

\begin{proof}
(i) This follows from Proposition~\ref{prop:tgrs-nearest}.

(ii) By Corollary~\ref{cor:stage1-lifting}, Steps~1 and~2 compute the list $L_{\C}^{\mathrm{lift}}(\by)$ and search it for a nearest codeword within distance $r$. Every codeword outside this list has distance at least $\nu$ from $\by$. Hence any codeword returned in Step~2 is nearest, and Step~3 correctly declares failure when $r\le\rho$.

Suppose the algorithm reaches Step~4. Then $r=\nu$ and no codeword in $L_{\C}^{\mathrm{lift}}(\by)$ is within distance $\nu$ of $\by$. By Lemma~\ref{thm:tail}, every codeword within distance $\nu$ has the prescribed last two coordinates and differs from $\by$ in exactly $\nu$ evaluation coordinates. The translation in Section~\ref{sec:tail} therefore reduces the search to decoding $\by'$ in the shortened code. A codeword of the shortened code within distance $\rho$ of $\by'$ would lift to an eligible codeword in $L_{\C}^{\mathrm{lift}}(\by)$, a contradiction.

For $0\le\ell\le k-3$, Theorem~\ref{thm:boundary} and Proposition~\ref{prop:small-s} guarantee that Step~5 returns a codeword at distance $\nu$ if one exists, and $\fail$ otherwise. For $\ell\in\{k-2,k-1\}$, the GRS decoder of Lemma~\ref{lem:grs-decoding}(i) gives the same guarantee, since $s+3>2\nu$ and no closer codeword exists. By the shortening reduction, Step~6 reconstructs a codeword $\hat\bc\in\C$ satisfying
\[
d(\by,\hat\bc)=d(\by',\hat\bc')=\nu.
\]
Since no codeword of $\C$ lies within distance $\rho$ of $\by$, this codeword is nearest. If Step~5 returns $\fail$, no codeword of $\C$ lies within distance $\nu$ of $\by$.

Finally, we analyze the computational complexity of Algorithm~\ref{alg:complete-trl}.
In Step~1, computing $L_{\C_{\fin}}(\by_{\fin},\rho)$ takes $O(n^2)$ field operations and produces $O(n)$ candidates by Lemma~\ref{prop:finite-direct}.
In Step~2, precomputing $w_i\chi_{j,i}$ for $j\in\{k-2,k-1\}$ and lifting the $O(n)$ candidates to $L_{\C}^{\mathrm{lift}}(\by)$ take $O(n^2)$ field operations as in the proof of Corollary~\ref{cor:stage1-lifting}. For each candidate $\hat\bc\in L_{\C}^{\mathrm{lift}}(\by)$, computing the Hamming distance $d(\by,\hat\bc)$ takes $O(n)$ operations since the code length is $n+2$, so finding a minimum-distance codeword among the $O(n)$ candidates also takes $O(n^2)$ operations.
Step~3 takes $O(1)$ operations.
In Step~4, evaluating $r_\ell(\alpha_i)$ for $1\le i\le n$ and forming $\by'$ take $O(n^2)$ field operations.
In Step~5, decoding $\by'$ costs $O(n^2)$ field operations by Theorem~\ref{thm:boundary}, Proposition~\ref{prop:small-s}, and Lemma~\ref{lem:grs-decoding}(i).
In Step~6, reusing the values $v_ir_\ell(\alpha_i)$ from Step~4 to reconstruct $\hat\bc$ takes $O(n)$ operations.
Combining all six steps, the total complexity is
\[
\underbrace{O(n^2)}_{\text{Step~1}}
+\underbrace{O(n^2)}_{\text{Step~2}}
+\underbrace{O(1)}_{\text{Step~3}}
+\underbrace{O(n^2)}_{\text{Step~4}}
+\underbrace{O(n^2)}_{\text{Step~5}}
+\underbrace{O(n)}_{\text{Step~6}}
=O(n^2).
\]
\end{proof}

\begin{corollary}
\label{cor:radius}
For either code in Theorem~\ref{thm:main},
let $d$ be its minimum distance and
$\tau:=\lfloor(d-1)/2\rfloor$ its unique-decoding radius.
\begin{enumerate}[label=(\roman*),leftmargin=1.6em,itemsep=1pt,topsep=1pt]
\item With $r=\nu$, the decoder corrects every error of weight at most $\tau$.
\item For $r\le\tau$, the decoder is a unique decoder at radius $r$.
\item The decoder does not require the value of $\tau$. If it is supplied, taking $r=\tau$ gives unique decoding up to $\tau$.
\end{enumerate}
\end{corollary}

\begin{proof}
The Singleton bound gives $\tau\le\nu$.
For part~(i), let $\by=\bc+\be$ with $\wt(\be)\le\tau$.
By Theorem~\ref{thm:main}, running the decoder with
$r=\nu$ returns a nearest codeword $\hat\bc$.
Then $d(\by,\hat\bc)\le d(\by,\bc)\le\tau$, and
$d(\bc,\hat\bc)\le2\tau<d$, so $\hat\bc=\bc$.
Parts~(ii) and~(iii) follow from
Theorem~\ref{thm:main} and
Definition~\ref{def:contracts}(ii).
\end{proof}

\begin{remark}
\label{rem:failure}
Failure at $r=\nu$ certifies that no codeword lies within distance $\nu$ of the received word. Beyond the unique-decoding radius, the nearest codeword need not be the transmitted codeword.
\end{remark}

We conclude this section with an explicit example
that illustrates the two-stage decoding procedure
and shows that the degree bound of three in $\theta$
in Lemma~\ref{thm:locator-family}(i) is sharp.

\begin{example}
\label{ex:cubic}
Let $q=2003$, $n=11$, $k=5$, $\ell=1$, $\eta=4$, $\delta=97$, $\ba=(0,1,\dots,10)$, and $\bv=(1,\dots,1)$. Consider $\C=\C_{5,1}(\ba,\bv,4,97)$ in Definition~\ref{def:trl}. Here $s=6$, $\rho=3$, and $\nu=4$.
The code $\C$ is MDS: the rows of its generator matrix encode $1$, $X+4X^5$, $X^2$, $X^3$, $X^4$ on $(0,\dots,10)$, the extension columns are $(0,0,0,0,1)^T$ and $(0,0,0,1,97)^T$, and all $\binom{13}{5}=1287$ maximal minors are nonzero over $\F_{2003}$. Hence, $\C$ is a $[13,5,9]_{2003}$ code.

The non-GRS property can be verified using the Schur square
$\C^{\star2}:=\operatorname{span}_{\F_q}
\{\bx*\by:\bx,\by\in\C\}$,
where $*$ denotes componentwise multiplication.
The dimension of the Schur square is invariant
under monomial equivalence.
Let $G_0,\dots,G_4$ denote the rows of the generator
matrix of $\C$.
The $13\times13$ matrix with rows $G_i*G_j$ for
$0\le i\le j\le4$, excluding $(i,j)=(2,2)$ and $(3,4)$,
has determinant $743$.
Thus, $\dim\C^{\star2}=13$, whereas a $[13,5]$ GRS
code has Schur-square dimension $9$.
Hence, $\C$ is non-GRS~\cite{beelen2022}.
Let $\mathcal G$ be an $[n+2,k]_q$ GRL code
as in~\cite[Def.~II.3]{sungrl2026}.
Puncturing $\mathcal G^{\star2}$ at the two extension
coordinates gives a subspace of the weighted evaluation space
of polynomials of degree at most $2k-2$, with multipliers
$v_i^2$, where $v_i$ are the nonzero multipliers of $\mathcal G$.
The kernel of the puncturing map has dimension
at most two, so
\[
\dim\mathcal G^{\star2}
\le\min\{n,2k-1\}+2=11
\]
for $n=11$ and $k=5$.
Hence, $\C$ is not monomially equivalent to
any such GRL code.

The shortened code $\D_1$ is an $[11,3,9]_{2003}$ code with message space $\langle1,\phi(X),X^2\rangle$, where $\phi(X):=X+4X^5$. The six products
\[
1,\quad\phi,\quad X^2,\quad\phi^2,\quad\phi X^2,\quad X^4
\]
have distinct degrees $0,5,2,10,7,4$ and remain independent under evaluation, so $\dim\D_1^{\star2}=6$, whereas a $[11,3]$ GRS code has Schur-square dimension $5$. Thus, $\D_1$ is non-GRS as well.

For the containing code $\operatorname{GRS}_{6}(\ba,\bv)$, the guarantee of~\cite[Thm.~2]{zhujin2026} requires $r<11-\sqrt{55}<4$ and hence does not cover $r=\nu=4$. The comparison concerns guaranteed radii only.

Encode the message $(1,2,3,4,5)$ and add errors $(10,16,25,37)$ at evaluation points $0,2,5,9$, with no errors in the last two coordinates. Stage I returns the empty list. The received extension symbols give $a=5$, $b=4$, $r_1(X)=4X^3+5X^4$, and $\by'=\by_{\fin}-\ev_{\ba,\bv}(r_1)$.
With $\xi_0=0$, the construction gives $I_0=\varnothing$ and $\Delta(\theta)=1+1076\theta+742\theta^2$. Algorithm~\ref{alg:gcd} retains $(S,b_S)$ with $S=\{1,3,6,10\}$, $b_S(\theta)=\theta-514$, and \eqref{eq:theta-J} gives $\theta(J)=514$. The tests $b_S(514)=0$, $\Delta(514)=59\ne0$ retain $(J,514)$, the error values $(10,16,25,37)$ are recovered, and the transmitted codeword is returned at distance four.

Finally, the same computation gives
\[
[\theta^3]\widehat\Lambda_\theta(X)=214+1614X\ne0,\qquad
\det\bigl(([\theta^j][X^a]\widehat\Lambda_\theta)_{0\le j,a\le3}\bigr)=140\ne0.
\]
The first identity gives $\deg_\theta\widehat\Lambda_\theta=3$. The second shows that $P_0,P_1,P_2,P_3$ span $\F_{2003}[\theta]_{\le3}$, so their gcd is one and the degree cannot be lowered by removing a common factor.
\end{example}

\section{Conclusion}
\label{sec:conclusion}

In this paper, we have developed deterministic $O(n^2)$
bounded-distance decoding algorithms for the single-twist
TGRS codes of Definition~\ref{def:tgrs} and the single-twist
TGRL codes of Definition~\ref{def:trl} up to radius $\nu$.
Our decoders return a nearest codeword whenever one exists
within the target radius and declare failure otherwise,
without assumptions on the minimum distance or restrictions
on the code rate.
For the TGRS codes, the remaining case is handled by
exact-weight syndrome decoding at weight $\nu$ for $s\ge3$
(Theorem~\ref{thm:boundary}) and by enumerating error supports
under the condition $\D_\ell\cap B_\rho(\by')=\varnothing$
for $s\in\{1,2\}$ (Proposition~\ref{prop:small-s}).
For $s\ge3$, using a rank-one or rank-two perturbation of the
Hankel matrix in \eqref{eq:param-system}, we construct
$\widehat\Lambda_\theta(X)$ of degree at most three in
$\theta$.
Polynomial gcd computations yield candidate error supports,
each of which determines at most one parameter value.
The resulting error vectors are verified by syndrome and
weight tests.
Consequently, when the minimum distance is known, the same
algorithms provide unique decoding up to the full
unique-decoding radius.
Finally, an explicit $[13,5,9]_{2003}$ example shows that
a TGRL code need not be monomially equivalent to an
ordinary GRL code and that the degree bound of three in
$\theta$ is attained.

\appendices

\section{Auxiliary Results}
\label{app:auxiliary}

This appendix establishes a lower bound on the number of parameter pairs yielding MDS or AMDS TGRL codes and presents a structured Hankel procedure used in the decoding algorithms.

\begin{proposition}
\label{prop:param-count}
Fix $3\le k<n\le q$, $0\le\ell\le k-1$, $\ba\in\F_q^n$ with distinct entries, and $\bv\in(\F_q^*)^n$.
For $(\eta,\delta)\in(\F_q^*)^2$, let $\C_{\eta,\delta}:=\C_{k,\ell}(\ba,\bv,\eta,\delta)$.
Then
\begin{equation*}
\begin{aligned}
\#\bigl\{(\eta,\delta)\in(\F_q^*)^2:\ d(\C_{\eta,\delta})\ge s+2\bigr\}
\ge (q-1)^2-
\begin{cases}
\binom nk,&\ell=k-1,\\
(q-1)\binom nk,&\ell=k-2,\\
(q-1)\binom{n+1}k,&0\le\ell\le k-3.
\end{cases}
\end{aligned}
\end{equation*}
Consequently, for fixed $n$ and $k$, the proportion of pairs with $d(\C_{\eta,\delta})\in\{s+2,s+3\}$ tends to $1$ uniformly in $\ba,\bv,\ell$ as $q\to\infty$ through prime powers.

\end{proposition}

\begin{proof}
Suppose $d(\C_{\eta,\delta})\le s+1$ and choose a nonzero $f\in S_{k,\ell,\eta}$ whose codeword has at least $k+1$ zero coordinates.
After scaling $f$ to be monic, let $I$ be its zero set among the evaluation points and write $P_I(X):=\prod_{\alpha\in I}(X-\alpha)$.
Since at most two zero coordinates are extension coordinates and $\deg f\le k$, we have $|I|\in\{k-1,k\}$.

If $|I|=k$, then $f=P_I$ and the twist relation becomes $1=\eta[X^\ell]P_I$.
This determines at most one value of $\eta$ for each $I$, which therefore accounts for at most $q-1$ pairs.
When $\ell=k-1$, the relation forces $[X^{k-1}]P_I\ne0$, so the first extension coordinate is nonzero.
The second must then vanish, which fixes $\delta=-[X^{k-2}]P_I/[X^{k-1}]P_I$ and leaves at most one pair for each $I$.

If $|I|=k-1$, both extension coordinates vanish and hence $f_{k-1}=f_{k-2}=0$.
These equalities force $\deg f=k$, since otherwise $\deg f\le k-3$ would contradict the existence of $k-1$ distinct roots.
Thus $f=(X-\tau)P_I$, where comparison of the coefficients of $X^{k-1}$ gives $\tau=[X^{k-2}]P_I$.
For $\ell\in\{k-2,k-1\}$, the twist relation gives $f_k=0$, a contradiction.
For $0\le\ell\le k-3$, the relation
\[
1=\eta[X^\ell]\bigl((X-\tau)P_I\bigr)
\]
determines at most one $\eta$ for each $I$, while $\delta$ may be any element of $\F_q^*$.
This case therefore contributes at most $(q-1)\binom n{k-1}$ pairs.

Summing over the possible zero sets gives an upper bound on the number of pairs with $d(\C_{\eta,\delta})\le s+1$.
Using $\binom nk+\binom n{k-1}=\binom{n+1}k$ and subtracting from $(q-1)^2$ yields the stated estimate.
Since $d(\C_{\eta,\delta})\le s+3$ by the Singleton bound, the uniform asymptotic statement follows by dividing the correction term by $(q-1)^2$ and letting $q\to\infty$ with $n$ and $k$ fixed.
\end{proof}

Finally, we give the deterministic $O(m^2)$ procedure used in the GRS syndrome decoder and Algorithm~\ref{alg:boundary} to compute Hankel ranks and determinants and solve nonsingular Hankel systems.
The procedure uses structured Gaussian elimination for matrices with displacement structure~\cite{gko1995}, specialized here to finite fields.
\begin{proposition}
\label{prop:hankel-structured}
Let $H=(h_{i+j})_{0\le i,j<m}$ be a Hankel matrix over $\F_q$ with $m\ge1$ and $2m\le q$.
Given $2m$ distinct elements of $\F_q$, the rank and determinant of $H$ can be computed deterministically in $O(m^2)$ field operations.
If $H$ is nonsingular, a fixed number of systems $H\bx=\mathbf b$ can be solved within the same bound.
The procedure works in every characteristic, allows vanishing leading principal minors, and uses $O(m^2)$ storage.
\end{proposition}
\begin{proof}
Partition the given nodes into $a_1,\dots,a_m$ and $b_1,\dots,b_m$, and put
\[
\phi(X):=\prod_{j=1}^m(X-a_j),
\qquad
\psi(X):=\prod_{i=1}^m(X-b_i).
\]
Let $V_a=(a_i^{j-1})_{1\le i,j\le m}$ and $V_b=(b_i^{j-1})_{1\le i,j\le m}$.
Take $C_\phi,C_\psi$ to represent multiplication by $X$ modulo $\phi,\psi$ in the basis $1,X,\dots,X^{m-1}$.
The Hankel structure implies that $C_\psi^TH-HC_\phi$ vanishes outside its last row and column.
Let $\bd$ be its last column and $\mathbf r^T$ its last row with the final entry replaced by zero.
Writing $\be_m$ for the last standard basis vector of $\F_q^m$, we obtain
\[
C_\psi^TH-HC_\phi=\bd\be_m^T+\be_m\mathbf r^T.
\]

Represent $M:=V_b^{-T}HV_a^{-1}$ by the two-column generators
\[
G:=V_b^{-T}[\bd\ \be_m],
\qquad
B:=V_a^{-T}[\be_m\ \mathbf r].
\]
The identities $V_aC_\phi=\diag(a_i)V_a$ and $V_bC_\psi=\diag(b_i)V_b$ give
\[
\diag(b_i)M-M\diag(a_j)=GB^T,
\qquad
M_{ij}=\frac{g_i\beta_j^T}{b_i-a_j},
\]
where $g_i$ and $\beta_j$ are the corresponding rows of $G$ and $B$.
The columns of $V_a^{-1}$ are the coefficient vectors of $\phi(X)/((X-a_i)\phi'(a_i))$, with the analogous formula for $V_b^{-1}$.
Polynomial multiplication, synthetic division and evaluation construct $\phi,\psi$ and both inverse matrices in $O(m^2)$ field operations.
The vectors $\bd,\mathbf r$ and the generators $G,B$ can then be formed within the same bound.

Elimination proceeds in a fixed column order by selecting the first nonzero entry among the remaining rows and skipping columns whose remaining entries vanish.
For a pivot $p:=M_{uv}\ne0$ in the current matrix, update the generators by
\[
\tilde g_i:=g_i-\frac{M_{iv}}p g_u,
\qquad
\tilde\beta_j:=\beta_j-\frac{M_{uj}}p\beta_v.
\]
The displacement identity gives
\[
\tilde g_i\tilde\beta_j^T
=(b_i-a_j)\left(M_{ij}-\frac{M_{iv}M_{uj}}p\right),
\qquad i\ne u,\quad j\ne v,
\]
so the Schur complement retains two-column generators.
Each column requires at most $O(m)$ entry evaluations and each pivot update costs $O(m)$ operations, giving deterministic elimination in $O(m^2)$ field operations.

The number of pivots gives $\rank M=\rank H$, and $\det H=0$ if fewer than $m$ pivots are found.
Otherwise the signed pivot product gives $\det M$, and
$\det H=\det V_b\det M\det V_a$.
The Vandermonde determinants are obtained from their product formulas in $O(m^2)$ operations.
For nonsingular $H$, the solution of $H\bx=\mathbf b$ is obtained from
$M\mathbf z=V_b^{-T}\mathbf b,
\qquad
\bx=V_a^{-1}\mathbf z$
using the stored elimination factors in $O(m^2)$ operations per right-hand side.
A fixed number of systems therefore has the same complexity, while the interpolation matrices and elimination factors require $O(m^2)$ storage.
Distinct nodes and nonzero pivots ensure that every division is valid in arbitrary characteristic.
\end{proof}

All Hankel matrices in the decoding algorithms have order $m\le\lfloor(s+2)/2\rfloor$. Hence $2m\le s+2\le n-1<q$, and the required nodes can be chosen from the evaluation set.
\FloatBarrier
\sloppy

\fussy

\end{document}